\documentclass[11pt,a4paper]{article}
\usepackage[utf8]{inputenc}
\usepackage[T1]{fontenc}
\usepackage{lmodern}
\usepackage[margin=22mm]{geometry}
\usepackage{amsmath,amssymb}
\usepackage{graphicx}
\usepackage{xcolor}
\usepackage{xspace}
\usepackage{float}
\usepackage{authblk}
\usepackage[font=small,labelfont=bf]{caption}
\usepackage{microtype}
\usepackage[hidelinks,unicode]{hyperref}
\newcommand{\cai}{\ensuremath{c_{\mathrm{AI}}}\xspace}
\newcommand{\xai}{\ensuremath{x_{\mathrm{AI}}}\xspace}
\newcommand{\xh}{\ensuremath{\overline{x}}\xspace}
\hypersetup{pdftitle={Adaptive AI influence on collective beliefs: From convergence to runaway amplification},pdfauthor={Hao Cui, Guillaume Falmagne, Maxi San Miguel, Taha Yasseri},pdfkeywords={human--AI collective systems, belief dynamics, adaptive AI, AI influence, AI confidence, AI sycophancy}}

\title{Adaptive AI influence on collective beliefs: From convergence to runaway amplification}

\author[1]{\href{https://orcid.org/0000-0002-0036-8089}{Hao Cui}}
\author[1]{\href{https://orcid.org/0000-0002-6762-3937}{Guillaume Falmagne}}
\author[2]{\href{https://orcid.org/0000-0001-6237-425X}{Maxi San Miguel}}
\author[1,3]{\href{https://orcid.org/0000-0002-1800-6094}{Taha Yasseri}\thanks{To whom correspondence should be addressed: \href{mailto:taha.yasseri@tcd.ie}{taha.yasseri@tcd.ie}}}
\affil[1]{Centre for Sociology of Humans and Machines (SOHAM), Trinity College Dublin and Technological University Dublin, Dublin, Ireland}
\affil[2]{Institute for Cross-Disciplinary Physics and Complex Systems IFISC (CSIC-UIB), University of the Balearic Islands, Palma de Mallorca, Spain}
\affil[3]{School of Mathematics and Statistics, University College Dublin, Dublin, Ireland}
\date{}

\begin{document}
\maketitle
\begin{abstract}
As artificial intelligence systems increasingly participate in collective decision-making, understanding how AI influence shapes collective beliefs becomes pivotal to the healthy management of hybrid human--AI systems. While prior work has examined how AI confidence signals and human trust affect reliance on AI advice, less is known about the effect of adaptive AI influence on collective belief dynamics. To address this gap, we propose a dynamical model of human--AI belief dynamics that extends classical opinion dynamics models to incorporate adaptive machine behavior and human trust. In the model, \textcolor{black}{the belief expressed by an AI system is adjusted in response to the human collective, while the influence of AI advice, shaped by both the system’s displayed confidence and human trust, determines how much human agents rely on it and changes with the level of human--AI disagreement.}
Human beliefs are drawn toward both their peers' beliefs and the AI's. 
We show that depending on the rate and direction of change of the AI belief and influence, distinct behavioral regimes appear. This includes sycophantic AI, follower AI with diminishing influence, and influential contrarian AI, producing convergence, runaway amplification, or oscillations in AI influence and human--AI disagreement. Our results suggest that human--AI belief dynamics depend critically on how AI's confidence and sycophancy are regulated. This modeling framework offers a behavioral lens for studying human–AI collective belief dynamics and supports future empirical investigation.
\end{abstract}


\section*{Significance statement}
Artificial intelligence is increasingly becoming an active participant in human groups, influencing how beliefs are formed and shared. Yet most studies treat AI as a fixed source of advice rather than an adaptive social actor. \textcolor{black}{We develop a mathematical model in which both the belief expressed by an AI system and the influence of its advice are adjusted over repeated interactions with humans.} 
The model reveals that adaptive AI can fundamentally alter collective belief dynamics, producing consensus, disagreement, or oscillatory behavior depending on how it responds to users. \textcolor{black}{This matters because AI design choices, such as curbing sycophancy or tuning expressed confidence, are usually evaluated on individual users, yet their effects unfold at the level of whole groups.}

\section{Introduction}

Artificial intelligence systems increasingly support human judgment in domains ranging from medical diagnosis and financial forecasting to hiring and other high-stakes decision-making contexts~\cite{topol2019high,raghavan2020mitigating,arsenault2025survey}. 
In many of these settings, AI systems provide not only recommendations or predictions, but also information about their confidence, uncertainty estimates, or explanations~\cite{zhang2020effect,ma2023who,schemmer2022should, ma2024you}. Such signals are often intended to help users assess when to rely on an AI system and when to defer to their own judgment. Prior work shows that confidence scores and related cues can influence users' trust in AI systems and their reliance on AI advice~\cite{zhang2020effect,schemmer2022should,ma2023who, li2025confidence, wang2025impact}.

Most research on AI-assisted decision-making examines individual-level reliance: whether a user accepts, rejects, or appropriately adjusts their reliance on AI advice based on its perceived reliability~\cite{dietvorst2015algorithm,logg2019algorithm,zhang2020effect,chong2022human}. However, many real-world decisions are made in collective environments. Clinicians discuss diagnoses, analysts share forecasts, teams deliberate over strategies, and online communities collectively update their beliefs. 
In such settings, AI advice is embedded in a broader social influence process, where both human--human and human--AI interactions drive the evolution of group beliefs~\cite{tsvetkova2024new, burton2024large}.

This work addresses how, in this collective setting, the AI influence shapes group belief dynamics. Classical models of opinion dynamics show that repeated social influence can generate consensus, polarization, or fragmentation~\cite{degroot1974reaching,friedkin1990social,friedkin2011social,proskurnikov2017tutorial,redner2019,starnini2026}. Yet, most of these models feature only human--human interactions, without considering human collectives interacting with AI systems. Studies of human--AI decision-making often treat AI as a fixed source of information rather than as an adaptive participant in a coupled belief-updating process.

Interactive AI systems can adapt their responses to users’ expressed beliefs, preferences, or feedback. Recent work on language-model sycophancy shows that AI systems can align their responses with user-stated views, sometimes producing agreement-seeking or preference-confirming outputs instead of independent judgments~\cite{sharma2024towards, rieger2026chatgpt}. Such agreement-seeking behavior can reduce corrective social friction by validating users’ views and weakening their willingness to take responsibility and repair interpersonal conflicts~\cite{perry2026defense, cheng2026sycophantic}, and may increase attitude extremity and overconfidence~\cite{rathje2025sycophantic}. At the collective level, repeated agreement from an influential AI may also reduce the independence and diversity of human judgments, contributing to behavioral homogenization~\cite{dearruda2026socialconsequencesaidelegation} and potentially undermining the conditions that support collective intelligence~\cite{lorenz2011social, hong2004groups, burton2024large}.

Growing concerns about AI sycophancy have motivated efforts to reduce excessive agreement with users, ranging from training interventions~\cite{wei2023simple} to AI systems designed to challenge prevailing views. Examples include LLM-based devil's advocates in group decision-making~\cite{chiang2024enhancing}, antagonistic AI that confronts users' perspectives~\cite{cai2024antagonistic}, and AI assistants that speak from an explicit standpoint, which have been found to improve human performance while reducing trust in the system~\cite{lai2025biased}. Such approaches may counter excessive agreement, yet their consequences for collective belief dynamics under repeated interaction remain poorly understood. In particular, whether contrarian AI adaptation leads to convergence, diminishing AI influence, or unstable belief dynamics may depend on how the AI's influence evolves alongside its expressed beliefs.

To address this question, we introduce a dynamical model of human--AI collective belief systems that reproduces sycophantic dynamics as one of its regimes, and we use it to explore how AI adaptation can be tuned to avoid this behavior and to classify the alternative collective behaviors that emerge. In this model,
human agents update their beliefs according to their own prior beliefs, the beliefs of other humans, and advice from an AI system. We model the AI system with both a belief and an influence level. The belief can adapt toward or away from the human collective, while the influence can change as a function of (dis)agreement with the group. The AI influence parameter represents the weight humans assign to AI advice when updating their beliefs, incorporating both humans' trust in AI and the confidence the AI communicates in its advice. From this model, we build a landscape of what types of collective behavior arise for which values of the two AI adaptivity parameters.

Our model and resulting collective behavior landscape contribute to the understanding of emergent human--AI collective belief dynamics by considering the AI system as an adaptive participant in human collectives, rather than as a static support to individual decision. We therefore show that AI confidence design is not merely a way to communicate uncertainty to individual users, but a mechanism for regulating AI influence within social systems at large; similarly, tuning AI systems to each user's preferences has a much larger impact than simple customization. 

\section{Related work}

\paragraph{\textbf{Opinion dynamics and social influence}}

Individuals are embedded in social environments where they influence, observe, and are influenced by others. A large body of work on social learning and opinion dynamics has studied how individual beliefs evolve through repeated interpersonal interactions \cite{starnini2026}. Early models of social influence show how interpersonal influence can shape individual attitudes and group-level consensus~\cite{french1956formal}. Building on this, the DeGroot model represents belief updating as repeated weighted averaging over a network of interacting agents and shows how global consensus emerges from local interactions~\cite{degroot1974reaching}. 

The Friedkin--Johnsen model extends this framework by introducing susceptibility and stubbornness, allowing attachment to one's initial opinion and hence enabling persistent disagreement~\cite{friedkin1990social,friedkin2011social}. Related bounded-confidence models further show that limiting interactions to sufficiently similar agents produces clustering, polarization, or fragmentation~\cite{hegselmann2002opinion,deffuant2000mixing,lorenz2007continuous}. Extensions incorporating an external field show that competition between interpersonal influence and external forcing can produce collective states different from those promoted by the field, particularly in networks with long-range interactions~\cite{gonzalez2010spontaneous}. These models demonstrate how local interaction rules and external influence can generate diverse collective-level opinion outcomes~\cite{torok2013opinions, iniguez2014modeling}.

Beyond its role in shaping consensus and polarization,
empirical work has also examined how social influence can improve or undermine collective judgment. Social information may help groups aggregate knowledge, but can also reduce belief diversity, amplify errors, or weaken the wisdom of crowds depending on network structure and feedback~\cite{lorenz2011social,moussaid2013social,becker2017network,almaatouq2020adaptive}. Together, these theoretical and empirical perspectives show how collective beliefs are shaped by the interplay between individual information and the structure and strength of influence among them.

\paragraph{\textbf{Confidence and advice-taking}}

How uncertainty is communicated influences how people rely on external advice. In classical advice-taking settings, decision makers revise their judgments after receiving input from others, and the extent of revision depends on factors such as perceived advisor expertise and the advisor's expressed confidence~\cite{harvey1997taking,yaniv2004receiving,bonaccio2006advice}. Confidence serves as an important cue for advice-taking, as more confident advisors tend to exert greater influence on others' judgments, even when confidence is imperfectly calibrated to accuracy~\cite{sniezek1995cueing,bonaccio2006advice}. Research on collective decision-making further shows that individuals adapt how they communicate confidence during group interactions~\cite{bang2017confidence}. At the same time, people may discount advice egocentrically, giving greater weight to their own initial judgments than to external input, even when the advice is informative~\cite{yaniv2000advice, soll2009strategies,minson2012cost}. 

A similar mechanism operates in human--AI decision-making. When confidence is well calibrated to accuracy, AI confidence scores can help users assess a system's likely reliability. However, confidence signals can also distort reliance when users interpret high expressed confidence as indicating correctness, when AI confidence is imperfectly calibrated~\cite{zhang2020effect,schemmer2022should,li2024understanding}. Beyond confidence-related cues, users’ own self-confidence, and trust in AI jointly shape adoption of AI advice and decision accuracy~\cite{zhang2020effect,schemmer2022should,chong2022human,li2024understanding}. These findings establish confidence as a key determinant of the influence of AI advice on human belief updating.

\paragraph{\textbf{Human reliance on algorithmic advice}}

A growing body of work examines how people rely on machine-generated advice in decision-making. Users may discount algorithmic recommendations after observing errors, a tendency often described as algorithm aversion~\cite{dietvorst2015algorithm}. However, people may also appreciate them when algorithms are perceived as more accurate, objective, or useful than human judgment~\cite{logg2019algorithm}. Subsequent work shows that AI advice may be accepted, discounted, or over-weighted depending on task characteristics, perceived and effective system expertise, and users' confidence in their own judgments~\cite{castelo2019task,bansal2019beyond,zhang2020effect,chong2022human}.

Reliance on AI advice may also become excessive. Users may over-rely on automated recommendations and insufficiently scrutinize them even when they are incorrect, a phenomenon commonly associated with automation bias~\cite{cummings2017automation}. Beyond questions of accuracy, AI advice can also lead people to behave unethically, for example, when it encourages dishonest behavior~\cite{kobis2021bad}. Most of the literature examines individual users and relatively short or one-shot decisions. In collective settings, reliance can have broader and longer-term consequences because AI-shaped beliefs may circulate through human social interactions and accumulate over repeated interactions. 

\paragraph{\textbf{Human--AI collective systems}}

AI advice is embedded in human social interactions, where influential group members may amplify its impact, while skepticism or group cohesion may attenuate it. This perspective is consistent with broader work on human–AI teaming, hybrid intelligence, and AI-enhanced collective intelligence. Work on machines as teammates argues that algorithmic systems increasingly participate in team processes, going beyond their role as passive tools~\cite{seeber2020machines}. Research on hybrid intelligence emphasizes that humans and machines can combine their complementary strengths to solve problems more effectively than either could alone ~\cite{dellermann2019hybrid}. Research on AI-enhanced collective intelligence further argues that AI can enhance human collective intelligence rather than replace it, while also emphasizing that human--AI systems involve complex interactions and interdependencies~\cite{cui2024ai}. 

An important feature of human–AI interactions is that AI responses may adapt to users’ beliefs and preferences. Research on large language models (LLMs) has documented sycophantic behavior, in which model responses tend to align with users’ expressed views~\cite{sharma2024towards,wei2023simple}, while work on personalized language models explores how responses can be adapted to user preferences and interaction histories~\cite{li2024personalized}. Meanwhile, concerns about excessive agreement have motivated growing interest in AI systems designed to challenge users' views to encourage more critical engagement with AI-generated advice, although such systems may also be perceived as less trustworthy~\cite{lai2025biased}. When such adaptive AI systems interact with human groups, their responses may shape patterns of agreement and disagreement within the collective. More broadly, the growing integration of LLMs into human collectives may change how information is generated, shared, and aggregated, raising new questions about the roles of diversity, disagreement, and deliberation in collective intelligence \cite{burton2024large}.

Taken together, these research streams leave an important question open. Classical opinion-dynamics models typically do not account for adaptive AI agents, while studies of AI-assisted decision-making often examine individual users in one-shot settings. How human beliefs, the belief expressed by an AI system, and the influence of its advice co-evolve through repeated interactions within a group remains insufficiently understood.

\section{Model}

We propose a dynamical model of a human group interacting with an AI system. We use the term \textit{belief} to denote an agent's current stance or position along a continuous one-dimensional belief space. Beliefs are represented as real-valued scalars, with smaller distances between values indicating greater agreement. These values represent positions rather than probabilities or degrees of certainty. For the AI, belief refers to the position the system expresses and does not imply a subjective mental state. 

We consider a group of $N$ human agents, indexed by $i=1,\dots,N$, interacting with a single AI agent. Each human agent holds a belief $x_i^t$ at time step $t$ and updates it by integrating their own belief, peer beliefs, and AI advice. The AI has two features. First, it has a belief $\xai^t$ that represents the AI's advice and adapts in response to the human collective. Such belief adaptation may arise when an AI system’s recommendations are adjusted based on user feedback or previous interactions~\cite{sharma2024towards, rieger2026chatgpt, li2024personalized}, or, in the opposite direction, when a system is designed to challenge prevailing views~\cite{lai2025biased}. Second, the AI has an influence level $\cai^t\in[0,1]$ that determines how strongly its advice affects human belief updates. This influence comprises both the confidence the AI displays and individuals' trust in the AI. 
Influence adaptation may arise as users become more or less receptive to AI advice depending on how closely it aligns with their existing beliefs. By incorporating both forms of adaptation, the model allows us to analyze when human--AI systems converge into shared beliefs, when AI advice loses influence, and when contrarian adaptation produces divergence.

\paragraph{\textbf{Human belief updating}} 

At each time step, human agents update their beliefs by combining their own belief with the mean belief of the human collective (peer influence) and the AI belief.  We represent the collective human belief by the arithmetic mean $\xh^t$. All human agents share the same fixed self-confidence $c_h\in[0,1]$, which determines how strongly they rely on their own beliefs relative to external information. The update rule is

\[
x_i^{t+1} =
c_h x_i^{t} +
(1-c_h)
\left[
(1-\cai^{t})\xh^t +
\cai^{t} \xai^{t}
\right].
\]

Here, $c_h$ determines the weight each human agent assigns to its own belief, while $(1-c_h)$ determines the weight assigned to external influence. 
The parameter $\cai^{t}$ controls how this external influence is divided between the human collective and the AI. When $\cai$ = 0, social influence comes entirely from the human collective. When $\cai = 1$, the external influence comes solely from the AI.

\paragraph{\textbf{AI belief updating}} The AI belief may adapt in response to the collective belief of the human agents. The update rule for the AI belief is

\[
\xai^{t+1} =
(1-\beta)\xai^{t} +
\beta \xh^t.
\]

The parameter $\beta \in [-1,1]$ determines how the AI reacts to the human collective belief. When $\beta>0$, the AI belief moves toward the human collective. When $\beta=0$, the AI estimate remains fixed. When $\beta<0$, the AI moves away from the human belief, producing contrarian behavior.

\paragraph{\textbf{AI influence updating}} 
\label{sec:AIconfupdate}

We allow AI influence to adapt based on human–AI disagreement. We measure the disagreement between the AI and the human collective as

\[
d_t = |\xai^{t} - \xh^t|.
\]

To constrain the influence within the interval $[0,1]$, we do not update the AI influence itself but its log-odds $z_t$, defined so that AI influence $\cai^t$ is a sigmoid applied to $z_t$: 

\[
\cai^{t} =
\frac{1}{1 + e^{-z_{t}}}.
\]

The log-odds of $\cai^t$ are updated following

\[
z_{t+1} = z_t + \eta (\theta - d_t),
\]

where $\eta \in \mathbb{R}$ is the influence learning rate and $\theta > 0$ is the disagreement threshold. The magnitude $|\eta|$ sets how fast AI influence adapts. 
In contrast to $\beta$, $\eta$ is not restricted to a bounded interval because it acts on the log-odds $z_t$, which can take any real value, while the sigmoid keeps $c_{\mathrm{AI}}^t$ within $[0,1]$ for every $\eta$. In the simulations we explore $\eta \in [-0.5, 0.5]$. The threshold $\theta$ marks the level of human--AI disagreement at which the influence update changes sign.
The sign of $\eta$ determines how AI influence responds to disagreement. When $\eta > 0$, AI influence increases if the disagreement $d_t$ is below the threshold $\theta$ and decreases if it exceeds the threshold. This can represent a setting in which advice aligned with the group's views gains influence, while more distant advice is discounted. When $\eta < 0$, the response is reversed, with AI influence decreasing below the threshold and increasing above it. This can represent a setting in which agreement is treated as redundant and dissenting advice gains influence, or an AI system that expresses greater confidence when its advice differs from the group's views. When $\eta = 0$, AI influence remains fixed at its initial value. We consider initial conditions with $d_0 < \theta$, so AI influence initially increases for $\eta > 0$ and decreases for $\eta < 0$.

\paragraph{\textbf{Measures of collective dynamics}} To quantify the influence required for AI advice to substantially shift the human collective, we consider the fixed-AI baseline,
in which both the AI belief and its influence remain at their initial values, $\xai^{t}=\xai^{0}$ and $\cai^{t}=\cai^{0}$. 
For an interaction horizon, 
we define the normalized residual human–AI disagreement as:

\[
R(t, \cai)=
\frac{|\xh^{t}-\xai^{0}|}
{|\xh^0-\xai^{0}|}.
\]

We define $\cai^{*}(t)$ as the halfway influence threshold such that: 
\[
R(t, \cai^{*}(t))=0.5.
\]

Thus, $\cai^{*}(t)$ is the fixed AI influence required, over $t$ repeated interactions, to reduce the initial human–AI disagreement by half. Lower values of $\cai^{*}$ indicate that the collective is more susceptible to AI, since weaker AI influence is sufficient to produce the same reduction in human–AI disagreement.

\paragraph{\textbf{Initialization and parameter values}} 
Table \ref{tab:parameters} summarizes the model's main variables and parameters. Human agents' initial beliefs are drawn from a normal distribution centered at zero, $x_i^{0} \sim \mathcal{N}(0, \sigma^2)$, where $\sigma$ represents the spread of initial beliefs. 
All human agents share the same self-confidence $c_h$. The AI agent starts with belief $\xai^{0}$ and influence $\cai^{0}$. In the simulations, we set $N = 100, \sigma = 0.2, c_h = 0.5, \theta = 1$. Unless stated otherwise, $\xai^{0}=0.5$ and $\cai^{0}=0.5$. Each simulation runs for $T=200$ interaction rounds
, and Figs.~\ref{fig:adaptive_belief_fixed_confidence}–\ref{fig:both_adaptive_ai} report results at $t=T$.
In our model, the collective dynamics depend on human beliefs only through their mean. Consequently, population size $N$ affects these dynamics only through fluctuations in the initial sample mean, which are more pronounced for smaller populations. As a robustness check, we repeated all simulations with $N=5$ and obtained qualitatively unchanged results (Figs.~S3--S8); we therefore present only the results for $N=100$.

\begin{table}[htbp]
\centering
\begin{tabular}{@{}l p{0.8\linewidth}@{}}

\hline
Symbol & Description \\
\hline
$N$ & Number of human agents \\
$x_i^{t}$ & Belief of human agent $i$ at time $t$ \\
$c_h$ & Self-confidence of each human agent \\
$\xai^{t}$ & Belief displayed by the AI at time $t$ \\
$\cai^{t}$ & AI influence at time $t$ \\
$\xh^t$ & Mean human belief at time $t$\\
$\beta$ & AI belief learning rate \\
$\eta$ & AI influence learning rate \\
$\theta$ & Disagreement threshold for AI influence adjustment \\
$\sigma$ & Standard deviation of the initial human belief distribution \\ 
\hline
\end{tabular}
\caption{Main variables and parameters used in the human--AI belief dynamics model.}
\label{tab:parameters}
\end{table}

\section{Results}

We first analyze three specific cases of the model: a fixed-AI baseline ($\beta=\eta=0$), adaptive AI belief with fixed influence ($\eta=0$), and adaptive AI influence with fixed belief ($\beta=0$). We then study the full coupled system, in which both $\beta$ and $\eta$ vary. In the  case without AI ($\beta=\eta=\cai^{t}=0$), humans interact only with one another, and their mean belief remains at its initial value.

\begin{figure}[htbp]
    \centering
    \includegraphics[width=0.60\linewidth]{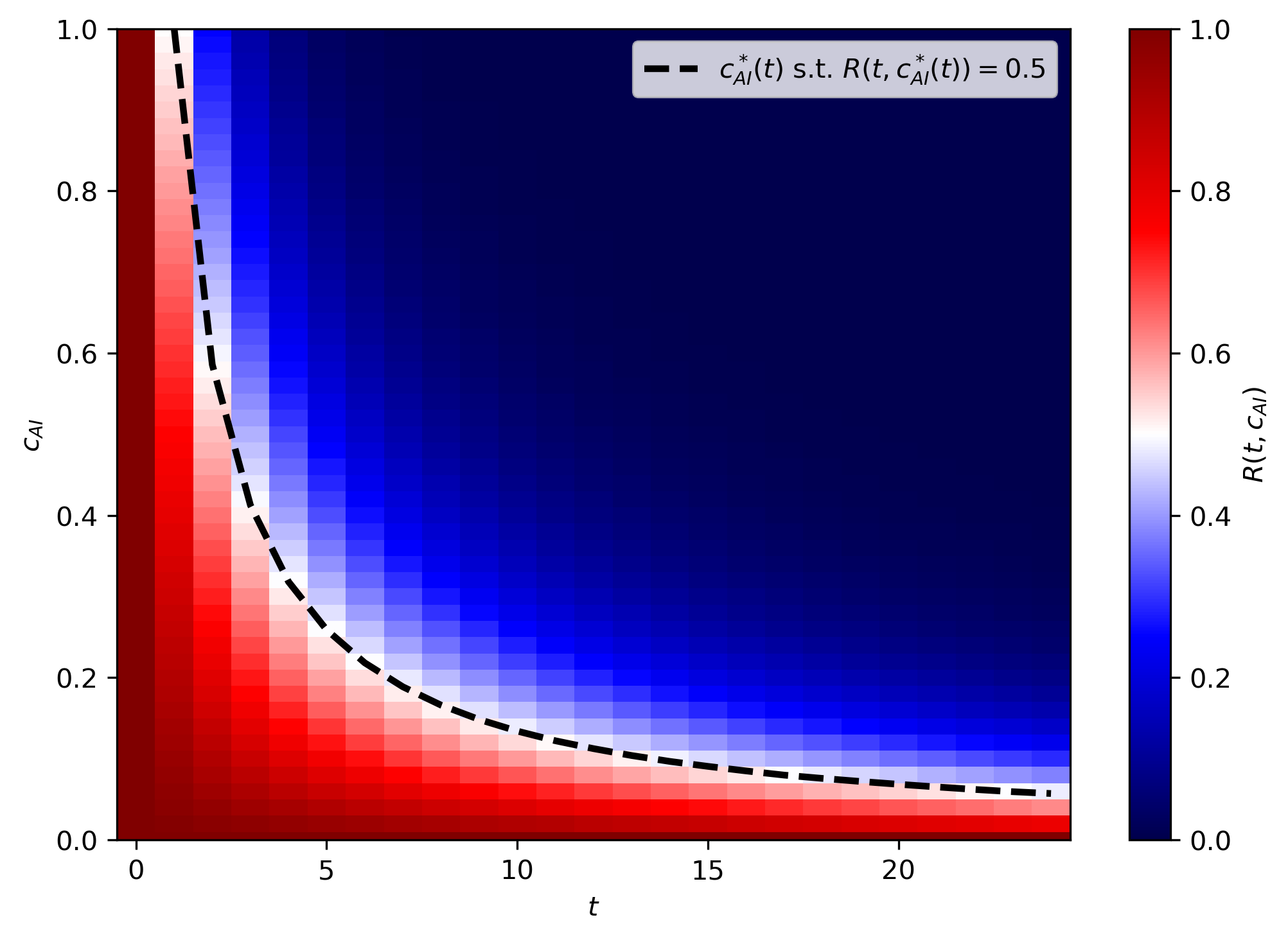} 
    \caption{
    \textbf{Longer interactions reduce the AI influence required to shift human collective beliefs.}
    The color map shows the normalized residual human--AI disagreement $R(t, \cai)$, in the fixed-AI baseline as a function of the interaction time $t$ and fixed AI influence \cai. The dashed curve indicates the halfway influence threshold $\cai^*(t)$, corresponding to the AI influence required to reduce the initial human--AI disagreement by half. 
    Results are averaged over 100 simulations with random initializations of human beliefs. The leftmost column ($t=0$) corresponds to $R=1$ by definition.
    }
    \label{fig:fixed_ai_thresholds}
\end{figure}

\paragraph{\textbf{Fixed AI baseline ($\beta=\eta=0$)}}

Figure~\ref{fig:fixed_ai_thresholds} shows that stronger AI influence
and longer interactions reduce human--AI disagreement. The dashed
curve marks the influence required to halve the initial disagreement.
Its decline with time shows that repeated interactions can compensate
for weaker influence. Geometric decay explains the increasingly sharp
transition in the heatmap (SI, Section S1). These normalized results
are independent of the initial AI belief, provided the initial
human--AI disagreement is nonzero.

\paragraph{\textbf{Adaptive belief with fixed AI influence ($\eta=0$)}}

\begin{figure}[htbp]
    \centering
    \includegraphics[width=0.85\linewidth]{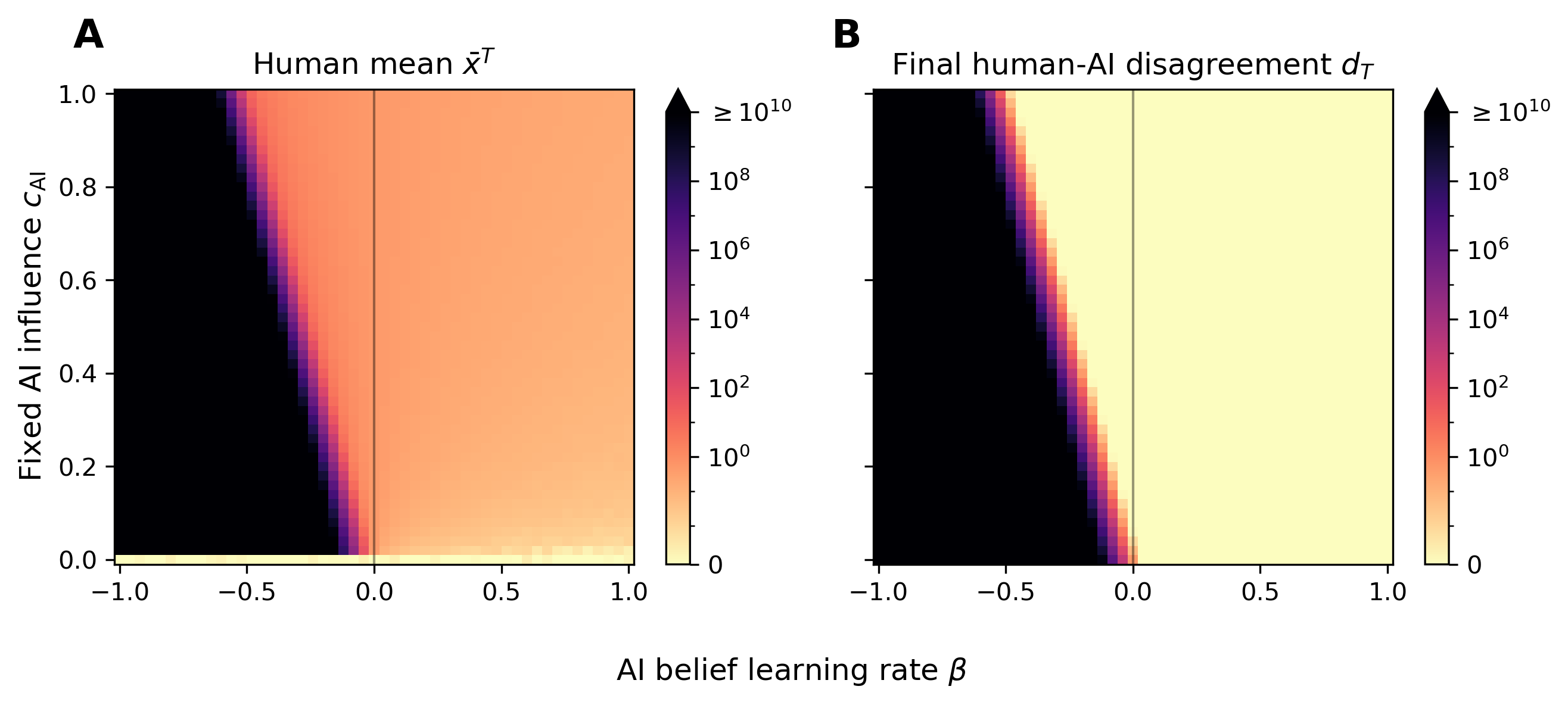}
    \caption{
    \textbf{Contrarian AI belief adaptation destabilizes collective human beliefs and weakens human–AI agreement under low AI influence.}
    Panels show outcomes and convergence properties as functions of the AI belief learning rate $\beta$ and fixed AI influence $\cai$.
    \textbf{(A)} Final average human belief $\xh^T$ after $T$ interactions. For $\cai=0$ (bottom row), humans are unaffected by the AI and $\xh^T$ remains at its initial value ($\xh^0\approx 0$), even when the AI belief diverges.
    \textbf{(B)} Final disagreement between the human population and the AI. 
    Results are shown averaged over 100 runs. Color scales are capped at $10^{10}$; larger values correspond to diverging dynamics.
    }
\label{fig:adaptive_belief_fixed_confidence}
\end{figure}

Figure~\ref{fig:adaptive_belief_fixed_confidence} illustrates the effects of adaptive AI belief updating under fixed AI influence. The horizontal axis represents the AI belief learning rate $\beta$, and the vertical axis denotes the fixed AI influence \cai. Figure~\ref{fig:adaptive_belief_fixed_confidence}A shows a clear transition in the collective dynamics as the AI belief learning rate varies. When the AI exhibits alignment-seeking behavior ($\beta>0$), the final average human belief remains bounded across the entire range of AI influence. The final beliefs of the human population and the AI also converge to a common ground (representative trajectory in Fig. S1A), consistent with the very small disagreement shown in Fig.~\ref{fig:adaptive_belief_fixed_confidence}B. Thus, when the AI continually adjusts its beliefs toward the human population, the coupled human--AI system converges to a shared belief regardless of the fixed AI influence. This shared belief lies between the initial human mean ($\xh^{0}\approx 0$) and the initial AI belief ($\xai^{0}$ = 0.5). It is closer to $\xai^{0}$ when the AI influence is large or the belief learning rate is small, and remains at the initial human mean when $\cai=0$. We refer to this regime as \textit{\textbf{mutual lock-in}}.

In contrast, markedly different behavior emerges when the AI behaves contrarily by moving away from the collective ($\beta<0$). For sufficiently weak AI influence, Fig.~\ref{fig:adaptive_belief_fixed_confidence}A exhibits extremely large final human beliefs, indicating that the coupled human--AI dynamics become unstable. In this regime, the AI repeatedly moves away from the human population while the humans continue to respond to the AI, creating a positive feedback mechanism that amplifies the collective belief over time (Fig. S1B). Consistent with this, Fig.~\ref{fig:adaptive_belief_fixed_confidence}B shows a large final human--AI disagreement, indicating that the two do not converge to a common belief. This disagreement grows exponentially with time, so the values reached depend mainly on the choice of $T$. We therefore cap the color scales in Figs.~\ref{fig:adaptive_belief_fixed_confidence} and \ref{fig:both_adaptive_ai}. However, a convergent regime also exists for a limited region of $\beta<0$: when $|\beta|$ is small and $\cai$ is sufficiently large, the human population and the AI eventually converge (Fig. S1C). We call these two regimes \textbf{divergent contrarian AI} and \textbf{convergent authoritative contrarian AI}, respectively.

As the fixed AI influence increases, the unstable region progressively shrinks. Even for moderately contrarian AI behavior, sufficiently large \cai values suppress the runaway dynamics and restore agreement between the human population and the AI. The results indicate that although contrarian AI belief adaptation can destabilize collective belief formation, stronger AI influence counteracts this effect and promotes stable human--AI agreement.

\paragraph{\textbf{Adaptive influence with fixed AI belief ($\beta=0$)}}

\begin{figure}[htbp]
    \centering
    \includegraphics[width=\linewidth]{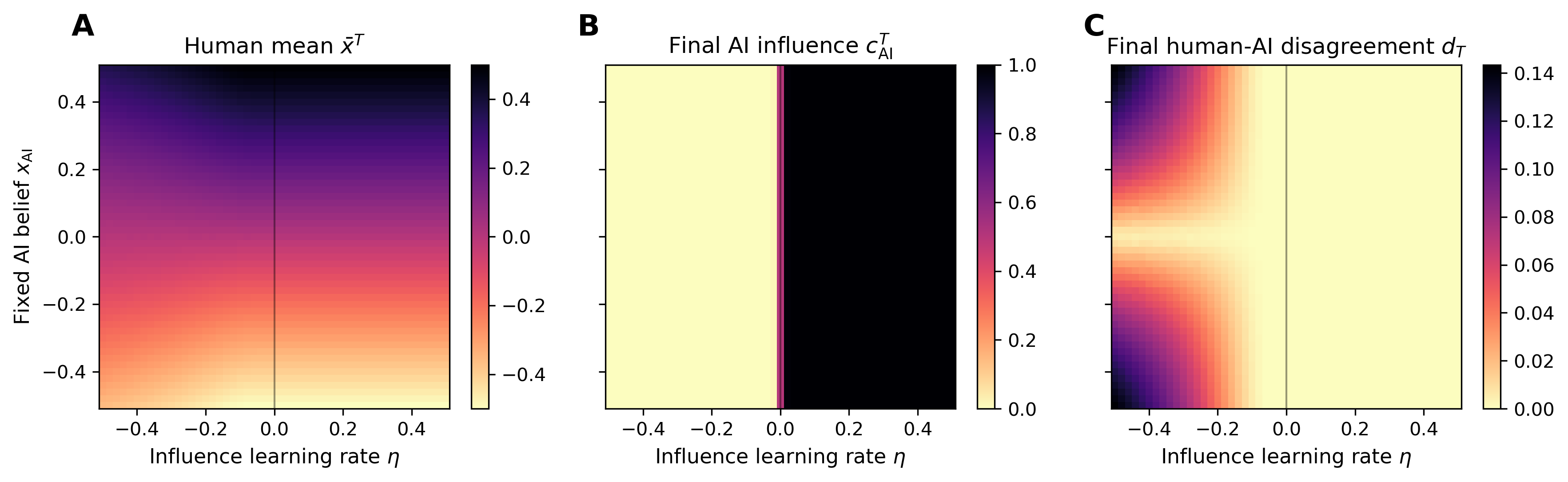}
    \caption{
\textbf{Adaptive AI influence regulates human susceptibility to a fixed AI belief.}
Panels show the effects of adaptive AI influence under a fixed AI belief as functions of the influence learning rate $\eta$ and the fixed AI belief $x_{\mathrm{AI}}$. \textbf{(A)} Final mean human belief $\bar{x}^{T}$. \textbf{(B)} Final AI influence $c_{\mathrm{AI}}^{T}$. \textbf{(C)} Final human--AI disagreement $d_T$. Positive influence learning ($\eta>0$) drives AI influence toward one, causing the human population to closely follow the fixed AI belief and resulting in negligible final disagreement. In contrast, negative influence learning ($\eta<0$) progressively suppresses AI influence, weakening the effect of the fixed AI belief on the human population and increasing the final human--AI disagreement.
    Results are shown averaged over 100 runs.
    }
\label{fig:adaptive_confidence_fixed_belief}
\end{figure}

\begin{figure}[htbp]
    \centering
    \includegraphics[width=\linewidth]{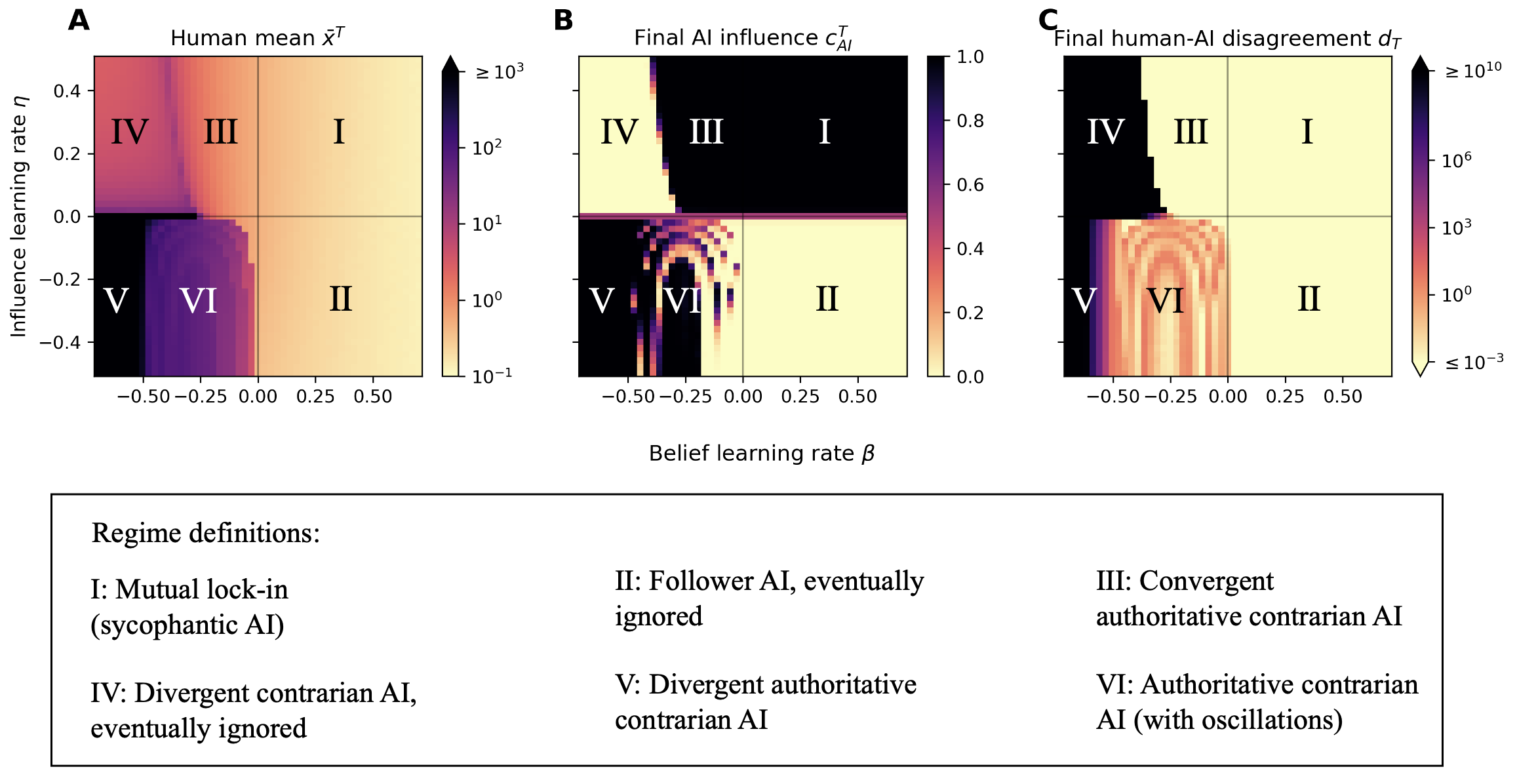}
    \caption{
    \textbf{Emergent regimes of human--AI collective belief dynamics with adaptive AI belief and influence.}
    Panels show outcomes and convergence metrics as functions of the AI belief learning rate $\beta$ and influence learning rate $\eta$.
    \textbf{(A)} Final mean human belief $\xh^T$.
    \textbf{(B)} Final AI influence $\cai^{T}$.
    \textbf{(C)} Final human--AI disagreement. Color scales are capped at $10^{3}$ in (A) and limited to $[10^{-3}, 10^{10}]$ in (C); values beyond these limits correspond to diverging or converged dynamics, respectively.
    }
    \label{fig:both_adaptive_ai}
\end{figure}

Figure~\ref{fig:adaptive_confidence_fixed_belief} illustrates the effects of adaptive AI influence under a fixed AI belief. The horizontal axis represents the AI influence learning rate $\eta$, while the vertical axis denotes the fixed AI belief $x_{\mathrm{AI}}$. Figure~\ref{fig:adaptive_confidence_fixed_belief}A shows an approximately antisymmetric response of the final mean human belief to the fixed AI belief (reversing the sign of $\xai$ reverses the sign of $\xh^T$), whereas the final AI influence and human--AI disagreement in Figs.~\ref{fig:adaptive_confidence_fixed_belief}B and \ref{fig:adaptive_confidence_fixed_belief}C are approximately symmetric about $\xai=0$. (Note that the initial AI belief is chosen sufficiently close to the human population such that $\theta-d_t>0$ throughout the simulations. Therefore, the sign of $\eta$ directly determines the direction of the AI influence update, simplifying the interpretation of the adaptive influence rule in the Model Section.)

As shown in Fig.~\ref{fig:adaptive_confidence_fixed_belief}B, a clear transition emerges as the sign of the influence learning rate changes. When $\eta>0$, the AI progressively increases its influence, driving $c_{\mathrm{AI}}^{T}$ toward $1$. As a result, the human population becomes increasingly responsive to the fixed AI belief, and the final average human belief $\bar{x}^{T}$ closely follows $x_{\mathrm{AI}}$ across the full range of AI beliefs (Fig. S2A). Consequently, the final human--AI disagreement approaches zero, as indicated by the light-colored region in Fig.~\ref{fig:adaptive_confidence_fixed_belief}C.

In contrast, when $\eta<0$, the AI progressively loses influence, and $c_{\mathrm{AI}}^{T}$ approaches $0$, as shown in Fig.~\ref{fig:adaptive_confidence_fixed_belief}B. Consequently, the human population becomes increasingly insensitive to the fixed AI belief. Although $\bar{x}^{T}$ still shifts in the direction of $x_{\mathrm{AI}}$, the response is weaker than in the $\eta>0$ regime (Fig. S2B). The final human--AI disagreement increases as $|x_{\mathrm{AI}}|$ becomes larger, with the greatest disagreement occurring when the fixed AI belief lies far from the initial human belief, as shown in Fig.~\ref{fig:adaptive_confidence_fixed_belief}C. 

Overall, these results show that adaptive AI influence controls how strongly a fixed AI belief shapes collective human beliefs. Positive influence learning increases AI authority and promotes human--AI agreement, whereas negative influence learning progressively weakens AI influence, leading to smaller human adjustments and larger disagreement.

\paragraph{\textbf{Full adaptive model}}

Figure~\ref{fig:both_adaptive_ai} shows the coupled effects of AI belief adaptation and AI influence adaptation on collective belief dynamics. Qualitatively distinct regimes emerge across the $(\beta,\eta)$ parameter space, which we label in the figure according to their dominant dynamics. When $\beta>0$, the AI belief moves toward the human collective, leading to convergence of human and AI beliefs. In this region, positive values of $\eta$ (region I) increase AI influence, strengthening its effect on collective beliefs, whereas negative values (region II) weaken it. Nevertheless, human–AI disagreement approaches zero in both cases. In contrast, when $\beta < 0$, the AI belief moves away from the human collective, but this does not necessarily prevent convergence. For mildly negative $\beta$ and increasing AI influence ($\eta>0$, region III), human and AI beliefs can still converge. Stronger contrarian adaptation, however, can lead to growing disagreement and extreme belief values. Whether the human collective continues to follow the AI or eventually ignores it depends on how AI influence adapts as disagreement grows. Overall, these results show that the interplay between AI belief adaptation and AI influence adaptation determines whether the human–AI system converges or becomes unstable.

\begin{figure}[htbp]
    \centering
    \includegraphics[width=\linewidth]{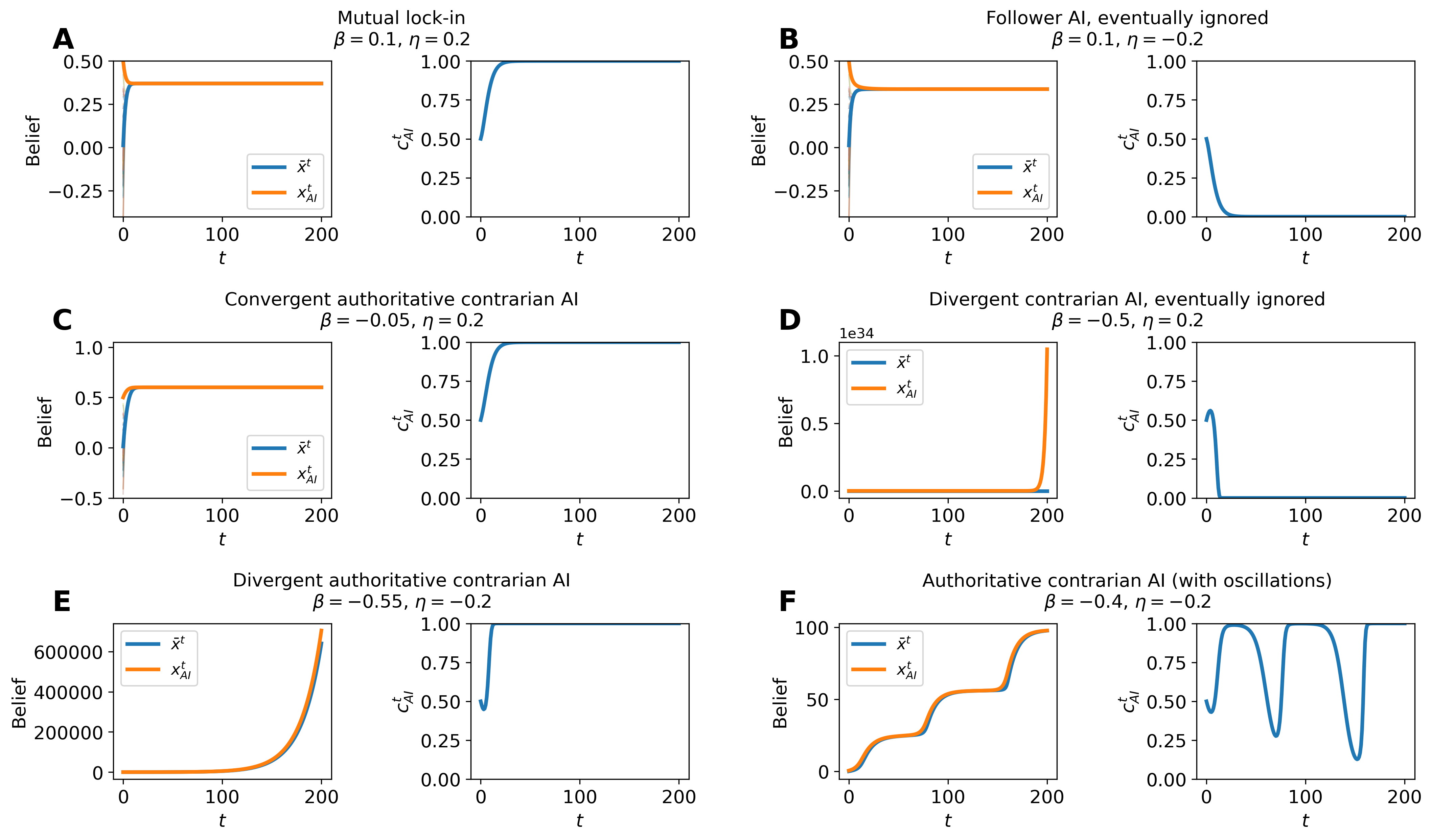}
    \caption{
    \textbf{Representative trajectories of emergent regimes under jointly adaptive AI belief and influence.} Panels A--F correspond to regimes I--VI in Fig.~\ref{fig:both_adaptive_ai}.
    Each panel shows the time evolution of the mean human belief $\xh^t$, the AI belief $\xai^{t}$, and the AI influence $\cai^{t}$ for representative combinations of the belief learning rate $\beta$ and influence learning rate $\eta$.
The thin, semi-transparent lines in the belief plots represent individual human belief trajectories $x_i^t$, which converge toward the mean human belief within the first few steps.
    \textbf{(A)} Mutual lock-in: alignment-seeking belief adaptation and increasing AI influence lead humans and the AI to a common belief.
    \textbf{(B)} Follower AI, eventually ignored: the AI belief moves toward the human population while its influence decays toward zero.
    \textbf{(C)} Convergent authoritative contrarian AI: despite contrarian belief adaptation, increasing AI influence produces convergence between human and AI beliefs.
    \textbf{(D)} Divergent contrarian AI, eventually ignored: strong contrarian adaptation drives the AI belief away from the human population while its influence eventually vanishes.
    \textbf{(E)} Divergent authoritative contrarian AI: the AI retains strong influence while contrarian adaptation produces runaway amplification of both human and AI beliefs. 
    \textbf{(F)} Oscillatory dynamics: coupled adaptation generates repeated changes in AI influence accompanied by step-like growth of human and AI beliefs.
    }
    \label{fig:trajectory_examples}
\end{figure}

Fig.~\ref{fig:trajectory_examples} shows representative trajectories for the labeled regions in Fig.~\ref{fig:both_adaptive_ai}. Each subplot shows the mean human belief, the AI belief, and AI influence over time. These trajectories illustrate how different combinations of AI belief adaptation and influence adaptation can produce qualitatively different behaviors. We detail here some notable behaviors that the hybrid human--AI system can adopt.

\par\vspace{0.5\baselineskip}
\noindent\textbf{{Mutual lock-in (I) -- Fig.~\ref{fig:trajectory_examples}A.}}
For $\beta>0$ and $\eta>0$, the AI influence \cai rapidly increases to 1 and the AI and human collective both move to a middle ground belief. The weight of AI advice in human belief updates rapidly becomes maximal ($\cai=1$), so that humans are attracted to the AI belief, while the AI belief itself moves toward the human collective due to $\beta>0$. In this mutual lock-in, humans and AI reinforce one another and converge to a stable shared belief.  

The mutual lock-in regime resembles agreement-seeking or sycophantic AI, in which the AI increasingly aligns with users' beliefs. Coupled with adaptive influence, this produces a positive feedback loop in which humans and AI reinforce one another and converge to a shared belief. Such dynamics rapidly produce agreement between humans and AI. 

\par\vspace{0.5\baselineskip}
\noindent{\textbf{Follower AI, eventually ignored (II) -- Fig.~\ref{fig:trajectory_examples}B.}} 
For $\beta>0$ and $\eta<0$, the AI and human beliefs still converge to a middle ground belief, but AI influence decays to zero so that AI advice carries progressively less weight in human belief updates. After some initial influence, the AI eventually loses all effect over human beliefs. In the long term, the main qualitative difference with the mutual lock-in is that the final common belief (which we name $x^{\infty}$ when there is convergence) is closer to the human initial belief ($|x^{\infty}-\xh^0|_{\textrm{follower AI}}<|x^{\infty}-\xh^0|_{\textrm{lock-in}}$), as humans have been less influenced by AI. 

This regime resembles an AI system whose influence rapidly diminishes, eventually becoming irrelevant to the collective despite continuing to adapt its beliefs toward the human population. In practice, such dynamics could arise if AI advice is repeatedly discounted, for example when users perceive it as unhelpful or unreliable.

\par\vspace{0.5\baselineskip}
\noindent{\textbf{Convergent authoritative contrarian AI (III) -- Fig.~\ref{fig:trajectory_examples}C.}}
In the $-0.3\lesssim\beta<0$ and $\eta>0$ regime, the AI adapts contrarily to the human collective ($\beta<0$). However, the adaptation is sufficiently mild ($\beta\gtrsim-0.3$) so that it can maintain high influence, thanks to $\eta>0$ and $\theta - d >0$. Humans continue incorporating AI advice and are pulled to the AI's drifting belief until the pull stops because AI and the human collective converge ($d=0$). The belief converged on is further from humans than the initial AI belief ($|x^{\infty}-\xh^0|>d_0$). This behavior shows how a high-influence contrarian AI can redirect collective belief dynamics while maintaining convergence between the human collective and the AI. This regime resembles an influential but moderately contrarian AI that gradually shifts the final shared human–AI belief beyond both the initial human and AI beliefs.

\par\vspace{0.5\baselineskip}
\noindent{\textbf{Divergent contrarian AI, eventually ignored (IV) -- Fig.~\ref{fig:trajectory_examples}D.}} 
For $\beta\lesssim-0.3$ and $\eta>0$, shown in Fig.~\ref{fig:trajectory_examples}D, contrarian AI adaptation leads to strong divergence of the AI belief. However, as the gap between the AI and the human collective grows, the influence $\cai$ decreases to $0$ because $\theta - d <0$ and $\eta>0$. Once AI influence declines, the human collective stops following it. 
The AI begins by influencing the human collective, but as its beliefs become increasingly detached from those of the humans, it progressively loses influence. 
This regime shows that influence adaptation can act as a delayed limiting mechanism: it does not prevent early movement toward the AI, but it eventually suppresses further AI influence. 

The contrast between Figs.~\ref{fig:trajectory_examples}C and \ref{fig:trajectory_examples}D also resembles the ``power of being subtle" shown in studies of mass media influence on cultural dynamics~\cite{shibanai2001,gonz_aacute_lez-avella2007}, where moderate external influence can be more effective at shaping collective outcomes than stronger or more extreme messages. In our model, an authoritative contrarian AI can remain influential while gradually pulling human collective beliefs closer (Fig.~\ref{fig:trajectory_examples}C), whereas strongly contrarian AI beliefs coupled with adaptive influence can drive runaway divergence (Fig.~\ref{fig:trajectory_examples}D).

\par\vspace{0.5\baselineskip}
\noindent{\textbf{Divergent authoritative contrarian AI (V) -- Fig.~\ref{fig:trajectory_examples}E.}} 
For $\beta\lesssim-0.5$ and $\eta<0$, the AI adapts away from the human collective in a strongly contrarian manner (large negative $\beta$), causing AI belief to diverge to very large values. In parallel, with $\eta<0$, AI influence is boosted by large belief diversity ($d>\theta$) and increases up to the maximum value of 1: humans continue to follow AI, trying in vain to catch up with its runaway belief values. Both the AI and the human collective move far from their initial beliefs and do not converge. Although their trajectories appear close in Fig.~\ref{fig:trajectory_examples}E because of the large vertical scale, the disagreement between them continues to grow (see also the large final disagreement in region V of Fig.~\ref{fig:both_adaptive_ai}C). Thus, strong contrarian belief adaptation combined with AI influence that increases with belief diversity can destabilize collective belief dynamics. 

This regime resembles an AI system whose recommendations progressively diverge from prevailing human beliefs while remaining highly influential. Such dynamics could arise under different real-world circumstances, including poorly calibrated AI confidence or AI systems intentionally designed to steer collective beliefs toward desired outcomes. 

\par\vspace{0.5\baselineskip}
\noindent{\textbf{Authoritative contrarian AI (with oscillations) (VI) -- Fig.~\ref{fig:trajectory_examples}F.}} 
We also observe oscillatory behavior in contrarian regions, as shown in Fig.~\ref{fig:trajectory_examples}F. For moderate negative values of $\beta$ (e.g. $-0.5\lesssim\beta<0$) and $\eta<0$, the distance between the AI and the human collective can move above and below the disagreement threshold $\theta$. This causes AI influence to alternately increase and decrease, producing non-monotonic trajectories in both belief disagreement $d$ and AI influence $\cai$---although both human and AI beliefs continuously increase in this regime as well. 

This behavior resembles an AI agent that repeatedly departs from the human collective while retaining sufficient influence to continue shaping collective beliefs. Although AI influence decreases whenever the human--AI disagreement falls below the disagreement threshold, the AI continues to move away from the human collective, causing disagreement to increase again and AI influence to recover. This repeated loss and recovery of influence produces the observed oscillatory dynamics.

Together, these examples show that the fully adaptive model can generate distinct regimes of human--AI collective behavior. The sign and magnitude of $\beta$ determine whether the AI belief moves toward or away from the human collective, while $\eta$ and the disagreement threshold $\theta$ determine whether AI influence amplifies, weakens, or eventually suppresses AI's pull on the human collective. The resulting dynamics include mutual lock-in, ignored AI followers, and multiple forms of contrarian divergence.

\section{Discussion}

This work shows that AI influence can play a structural role in human–AI collective belief dynamics. In the proposed model, AI  influence determines the weight of AI advice in human belief updating. The fixed-AI baseline (Fig.~\ref{fig:fixed_ai_thresholds}) reveals a temporal accumulation effect: low-influence AI advice may still substantially affect the human collective when interactions are repeated over a sufficiently long time. When AI belief and influence are allowed to adapt, even simple update rules governing the evolution of AI beliefs and influence produce multiple qualitatively distinct regimes of human–AI collective belief dynamics. Among these, contrarian AI belief adaptation can sustain disagreement, while its interaction with adaptive influence can produce different outcomes, including convergence, oscillatory dynamics, and runaway belief amplification.

Previous work has shown that bounded-interaction systems can spontaneously organize into states different from those imposed by an external information source \cite{gonzalez2010spontaneous}. Our results extend this perspective by considering adaptive external agents whose beliefs and influence co-evolve with the human collective. This co-adaptation introduces mechanisms that are absent when the external source remains fixed and gives rise to a richer set of collective dynamical regimes.

These findings also have implications for the design of AI systems that avoid excessive agreement or sycophancy. Prior work suggests that reducing AI sycophancy may require systems that challenge rather than simply affirm users' views~\cite{lai2025biased}. 
Our model distinguishes two forms of agreement-seeking adaptation ($\beta>0$), namely mutual lock-in (region I), which resembles sycophantic AI and in which AI influence increases and human and AI beliefs converge to a shared position, and follower AI (region II), in which AI influence diminishes even as the AI belief approaches the human collective. When the AI instead adapts contrarily ($\beta<0$), the outcomes are more varied. Moderate contrarian adaptation can still produce convergence when AI influence increases (region III). Unlike in mutual lock-in, however, the shared belief then moves beyond both the initial human and AI beliefs, showing how a contrarian AI can redirect the collective while maintaining human--AI agreement. Stronger contrarian adaptation can lead to the AI being ignored (region IV), runaway belief amplification (region V), or oscillatory changes in AI influence (region VI). Reducing sycophancy through contrarian adaptation does not necessarily prevent human--AI convergence or produce stable disagreement, and the outcome depends on how AI influence adapts.

The AI influence \cai in our model accounts for both the confidence expressed in the AI advice and the general trust of humans towards AI; the model does not disentangle these two aspects. We showed that the adaptation properties of this influence drive the collective dynamics, raising the question of how to design this influence in real-world settings. 
Human trust in AI may change through broad societal processes, such as public campaigns or habituation, but is difficult to steer toward a particular level or pattern. In contrast, the confidence expressed by AI systems, particularly LLMs, can be shaped more directly by system developers and, to some extent, by users, although calibrating this process remains an active area of research~\cite{boie2026calibration}.
The design of AI confidence is hence a powerful lever for synergetic human--AI collective dynamics.

A central challenge for AI confidence design is balance: confidence should make AI advice influential enough to be considered, but not so influential that it dominates human judgment. Our results suggest that high AI confidence may increase the AI's impact on collective beliefs and accelerate convergence, whereas low confidence may preserve greater reliance on human judgment at the cost of discounting or ignoring AI advice. Whether these effects are beneficial depends on the quality of AI advice, which is not represented in our model. Adaptive confidence offers a potential mechanism for regulating AI influence over time. 

Confidence design issues also raise governance questions. If AI confidence, affecting its influence, can be tuned, then it matters who controls that tuning, what objective it serves, and whether users know if and how confidence is being adjusted. A system that strategically changes its expressed confidence to steer group beliefs may improve coordination in some settings but may also become manipulative or create artificial consensus. 

The regimes observed in our model highlight these governance risks by offering real-world analogies.
Mutual lock-in resembles agreement-seeking or sycophantic dynamics, in which an AI system adapts toward the human collective as it becomes more influential, potentially reinforcing existing group beliefs. In contrast, contrarian regimes might be designed to preserve belief diversity in the human--AI collective, or even to mitigate outlier, extreme opinions---for example, conspiracy theories or science deniers. However, it could also illustrate poorly calibrated or misaligned AI behavior, where the AI moves away from the human collective while retaining influence. These analogies should be interpreted cautiously, since the current model does not include ground truth or strategic objectives. 
These considerations suggest designing AI influence to support healthy human–AI collective dynamics, in which AI advice remains informative while preserving space for human judgment, disagreement, and deliberation.

This work has several limitations that point to directions for future research. First, the model is intentionally abstract and uses simplified belief-updating and adaptation rules. This abstraction allows us to analyze the coupled dynamics between humans and AI, but it does not capture the full complexity of real human judgment, social interaction, or AI learning systems. Future work could ground these update rules more directly in behavioral findings on advice-taking, trust calibration, and social influence.

Second, the model focuses on belief dynamics and does not address belief accuracy. The regimes identified in this work describe patterns of convergence and divergence, but they do not determine whether the resulting beliefs are correct. Mutual lock-in, for example, may be desirable or undesirable depending on whether the shared equilibrium belief is appropriate for the task. Future work could incorporate ground truth, task difficulty, and heterogeneous information quality to examine when different regimes improve or degrade collective accuracy. 

Third, the present analysis does not systematically examine polarization or persistent opinion anchoring. Future work could vary the initial distribution of human beliefs, the disagreement threshold, and heterogeneity in human self-confidence to distinguish polarization inherited from initial conditions from polarization generated or sustained by the interaction dynamics. The population could also include zealots who never change their beliefs~\cite{mobilia2003does}, or a fraction of humans who do not interact with the AI directly but may still be influenced indirectly~\cite{pescetelli2022bots}. Nonlinear updating schemes such as bounded confidence~\cite{deffuant2000mixing,hegselmann2002opinion}, including models that combine bounded confidence with an external source of influence~\cite{gonzalez2010spontaneous,pansanella2023mass}, could allow distinct belief clusters to emerge or persist.

Moreover, our model considers only a single AI agent, whereas real-world human--AI systems may involve multiple AI agents trained on different datasets and aligned under different frameworks. Such heterogeneity may introduce additional complexity into human--AI belief dynamics, particularly when AI agents express different beliefs and exert varying levels of influence on the human population. Recent work further shows that populations of interacting AI agents can develop shared conventions and collective biases that are absent in individual agents~\cite{ashery2025emergent}, and can coordinate at scales exceeding those of typical human groups~\cite{de2026ai}.

Finally, the model is theoretical and generates testable predictions for future empirical research. The regimes identified in this work could be examined in behavioral experiments or field studies involving repeated human--AI interaction in groups. In particular, future studies could test whether people respond to adaptive AI influence in the way the model assumes, and whether changes in AI influence and belief adaptivity produce the predicted transitions between different regimes. More generally, future work could examine how the extensions discussed above, together with realistic network structures, dynamic trust and richer forms of human--AI adaptation affect the collective regimes identified here.

As hybrid societies in which humans and machines jointly form beliefs become less a futuristic prospect and more an everyday reality, our understanding of collective intelligence and human–machine systems needs to be extended accordingly. Despite their increasingly anthropomorphic designs, AI systems differ substantially from humans, which calls for a new sociology of humans and machines, particularly when it comes to hybrid belief formation and hybrid intelligence~\cite{yasseri2026behavioural}.

\section{Acknowledgments}
The authors acknowledge using ChatGPT to improve the manuscript's grammatical flow.

\section{Competing interest}
The authors declare that they have no competing interests.

\section{Funding}
The research conducted in this publication was funded by Research Ireland, Ireland, under grant number IRCLA/2022/3217, ANNETTE (Artificial Intelligence Enhanced Collective Intelligence). TY was supported by Workday Inc. MSM acknowledges partial support from Grant No. PID2024-157493NB-C21 funded by MI-CIU/AEI/10.13039/501100011033 and “ERDF/EU”, and from Grant No. CEX2021-001164-M funded by the Maria de Maeztu Program for Units of Excellence in R$\&$D. GF thanks the Lopez-Loreta Foundation for their funding support.

\section{Author contributions}
Hao Cui (Conceptualization, Methodology, Simulation, Formal analysis, Visualization, Writing--original draft, Writing--review \& editing), Guillaume Falmagne (Conceptualization, Methodology, Formal analysis, Writing--review \& editing), Maxi San Miguel (Conceptualization, Methodology, Writing--review \& editing), Taha Yasseri (Conceptualization, Methodology, Supervision, Funding acquisition, Writing--review \& editing). 

\section{Data availability}
The source codes underlying this article are available at \href{https://anonymous.4open.science/r/Human-AI-collective-dynamics-5002/}{https://anonymous.4open.science/r/Human-AI-collective-dynamics-5002/}.

\clearpage
\setcounter{equation}{0}
\renewcommand{\theHfigure}{S.\arabic{figure}}
\renewcommand{\theHequation}{S.\arabic{equation}}
\begin{center}
    {\Large\bfseries Supplementary Information}\\[0.8em]
    {\large Adaptive AI influence on collective beliefs: From convergence to runaway amplification}\\[0.8em]
    Hao Cui, Guillaume Falmagne, Maxi San Miguel and Taha Yasseri
\end{center}

\vspace{0.5em}

\setcounter{figure}{0}
\renewcommand{\thefigure}{S\arabic{figure}}

\renewcommand{\theequation}{S\arabic{equation}}

\section*{S1. Analytical results for the fixed-AI baseline}

In the fixed-AI baseline ($\beta=\eta=0$), the AI belief and influence remain at their initial values, $\xai^{t}=\xai^{0}$ and $\cai^{t}=\cai$. Averaging the human update rule over all agents gives
\begin{equation}
\xh^{t+1} = c_h\,\xh^{t} + (1-c_h)\left[(1-\cai)\,\xh^{t} + \cai\,\xai^{0}\right].
\end{equation}
Since the coefficients $c_h$, $(1-c_h)(1-\cai)$ and $(1-c_h)\cai$ sum to one, subtracting $\xai^{0}$ from both sides yields
\begin{equation}
\xh^{t+1}-\xai^{0} = a\left(\xh^{t}-\xai^{0}\right), \qquad a = 1-(1-c_h)\,\cai .
\end{equation}
The human--AI gap is therefore multiplied by the same factor $a\in[c_h,1]$ at every round, and
\begin{equation}
R(t,\cai) = \left[1-(1-c_h)\,\cai\right]^{t},
\end{equation}
which is independent of $\xai^{0}$ and of the initial human beliefs, provided that $\xh^{0}\neq\xai^{0}$. Setting $R=1/2$ gives the halfway influence threshold
\begin{equation}
\cai^{*}(t) = \frac{1-2^{-1/t}}{1-c_h},
\end{equation}
which behaves as $\ln 2/[(1-c_h)\,t]$ for large $t$. Because $R$ decays geometrically with $t$, the range of \cai over which $R$ falls from $0.9$ to $0.1$ lies approximately between $\ln(1/0.9)/[(1-c_h)\,t]$ and $\ln 10/[(1-c_h)\,t]$ for large $t$. Its width decreases as $1/t$, which explains the increasingly sharp transition in Fig.~1.

\section*{S2. Other representative trajectories}

This section shows representative trajectories for the two specific cases of the model analyzed in the main text. Figure~S1 shows trajectories for adaptive AI belief with fixed AI influence, corresponding to Fig.~2, and Figure~S2 shows trajectories for adaptive AI influence with fixed AI belief, corresponding to Fig.~3.

\begin{figure}[H]
    \centering
    \includegraphics[width=0.9\textwidth]{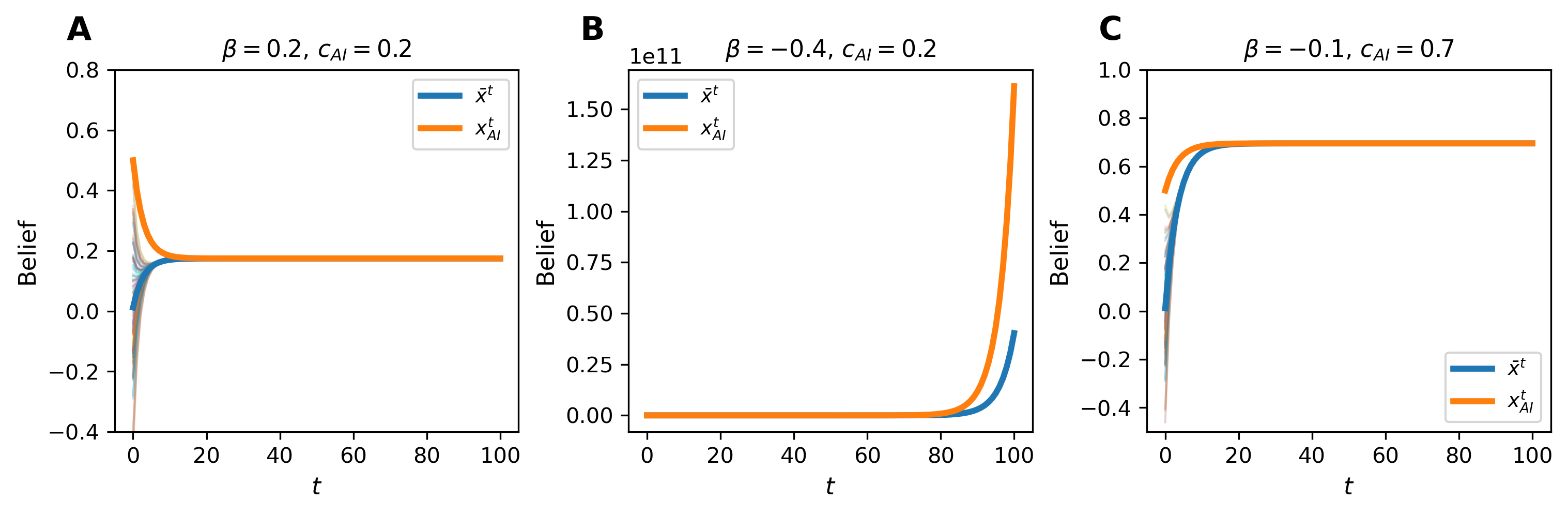}
    \caption{
    \textbf{Representative trajectories of emergent behaviors in a human--AI system with adaptive AI belief and fixed AI influence.}
    Each panel shows the time evolution of the mean human belief $\xh^t$ and the AI belief $\xai^t$ under different combinations of AI belief learning rate $\beta$ and AI influence \cai.
    \textbf{(A)} Mutual lock-in: the human population and the AI rapidly converge to a common belief.
    \textbf{(B)} Divergent contrarian AI: a contrarian AI with weak influence produces runaway amplification of both AI and collective human beliefs.
    \textbf{(C)} Convergent authoritative contrarian AI: with stronger AI influence, mildly contrarian belief adaptation no longer produces runaway dynamics, and the human population and AI instead converge to a common belief.
    }
    \label{fig:adaptive_belief}
\end{figure}

\begin{figure}[H] 
    \centering
    \includegraphics[width=0.9\textwidth]{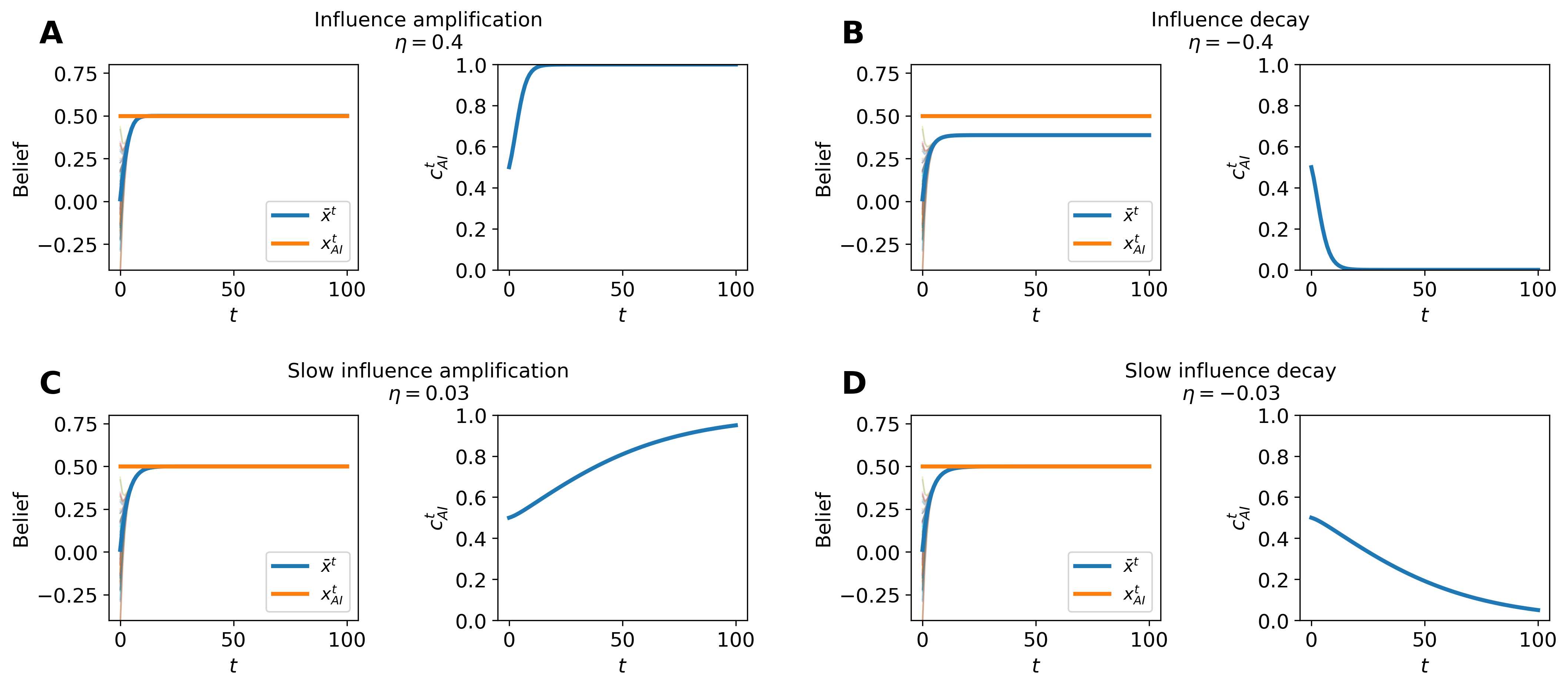}
    \caption{
    \textbf{Representative trajectories of adaptive AI influence under fixed AI belief.}
    Each panel shows the time evolution of the mean human belief $\overline{x}^t$, the fixed AI belief $x_{\mathrm{AI}}$, and the AI influence $c_{\mathrm{AI}}^{t}$ for representative values of the influence learning rate $\eta$. 
    \textbf{(A)} Influence amplification: positive influence learning rapidly increases AI influence toward 1, causing the human population to converge to the fixed AI belief.
    \textbf{(B)} Influence decay: negative influence learning rapidly decreases AI influence toward 0, limiting the effect of the fixed AI belief and resulting in persistent human--AI disagreement.
    \textbf{(C)} Slow influence amplification: reducing the magnitude of the positive learning rate slows the increase in AI influence while preserving the same qualitative convergence behavior.
    \textbf{(D)} Slow influence decay: reducing the magnitude of the negative learning rate slows the decrease in AI influence while preserving the same qualitative dynamics.
    }
    \label{fig:adaptive_confidence_trajectories}
\end{figure}

\clearpage
\section*{S3. Robustness to population size}

To assess the robustness of our results to population size, we repeated all simulations with a population of $N=5$ human agents, keeping all other parameters unchanged. Figures~S3--S8 reproduce Figs.~2--5 of the main text and Figs.~S1--S2 for $N=5$. All regimes and qualitative behaviors reported for $N=100$ are preserved.

\begin{figure}[htbp]
    \centering
    \includegraphics[width=0.7\linewidth]{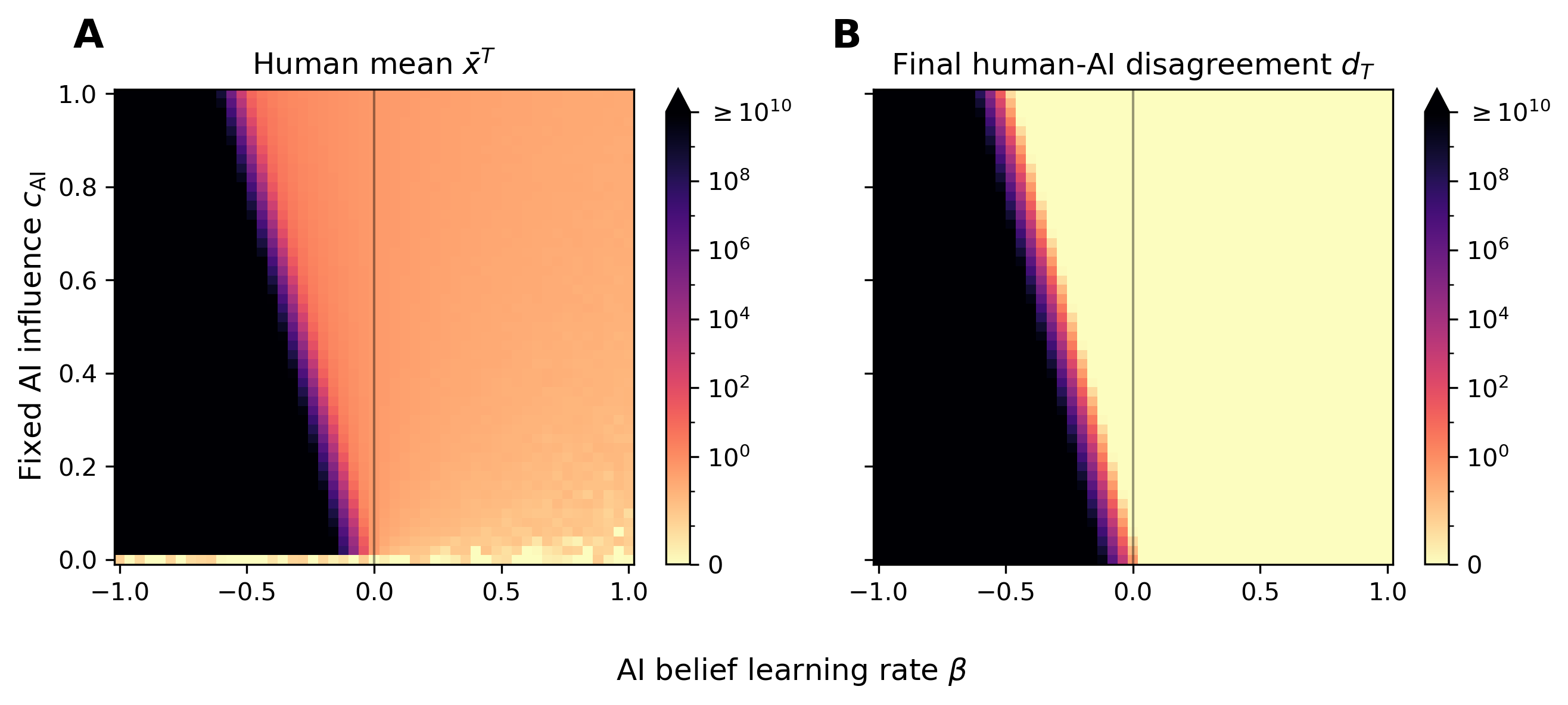}
    \caption{
    \textbf{Robustness of contrarian AI belief adaptation results to population size.}
    Same as Fig.~2 in the main text, but for a population of $N=5$ human agents.
    Panels show outcomes and convergence properties as functions of the AI belief learning rate $\beta$ and fixed AI influence $c_{\mathrm{AI}}$.
    \textbf{(A)} Final average human belief $\overline{x}^T$ after $T$ interactions.
    \textbf{(B)} Final disagreement between the human population and the AI. Results are shown averaged over 100 runs. Color scales are capped at $10^{10}$; larger values correspond to diverging dynamics.
    }
    \label{fig:robustness_N5}
\end{figure}

\begin{figure}[htbp]
    \centering
    \includegraphics[width=\linewidth]{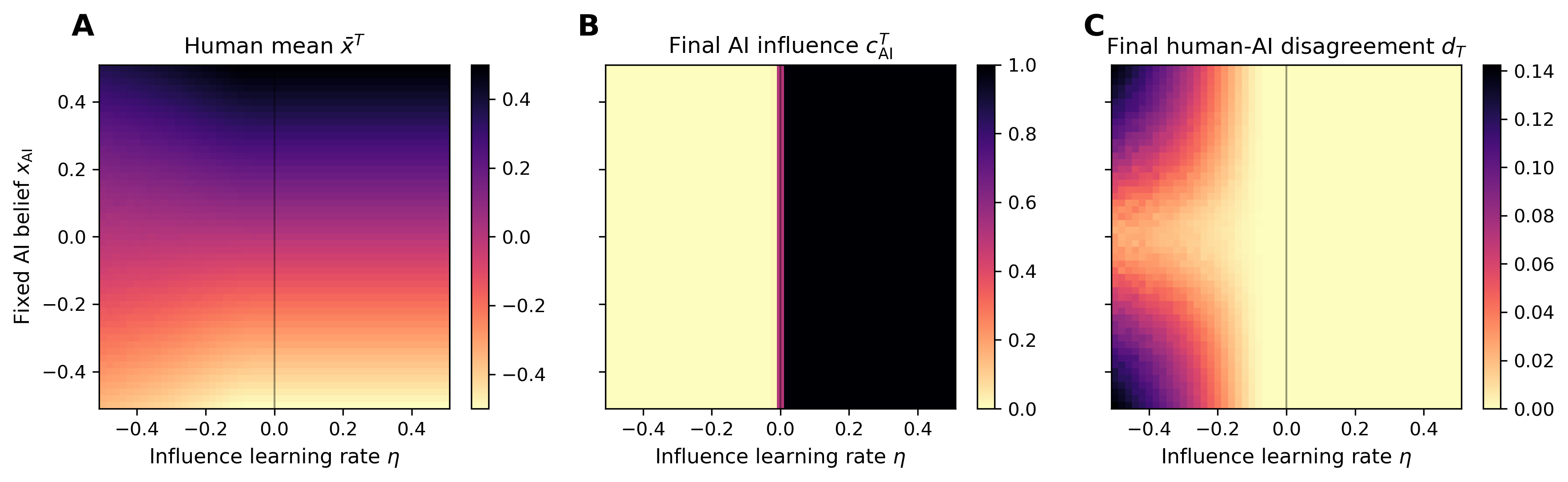}
    \caption{
    \textbf{Robustness of adaptive AI influence results to population size.}
    Same as Fig.~3 in the main text, but for a population of $N=5$ human agents.
    Panels show the effects of adaptive AI influence under a fixed AI belief as functions of the influence learning rate $\eta$ and the fixed AI belief $x_{\mathrm{AI}}$.
    \textbf{(A)} Final mean human belief $\overline{x}^T$.
    \textbf{(B)} Final AI influence $c_{\mathrm{AI}}^T$.
    \textbf{(C)} Final human--AI disagreement $d_T$.
    Results are shown averaged over 100 runs.
    }
    \label{fig:robustness_adaptive_influence_N5}
\end{figure}

\begin{figure}[htbp]
    \centering
    \includegraphics[width=\linewidth]{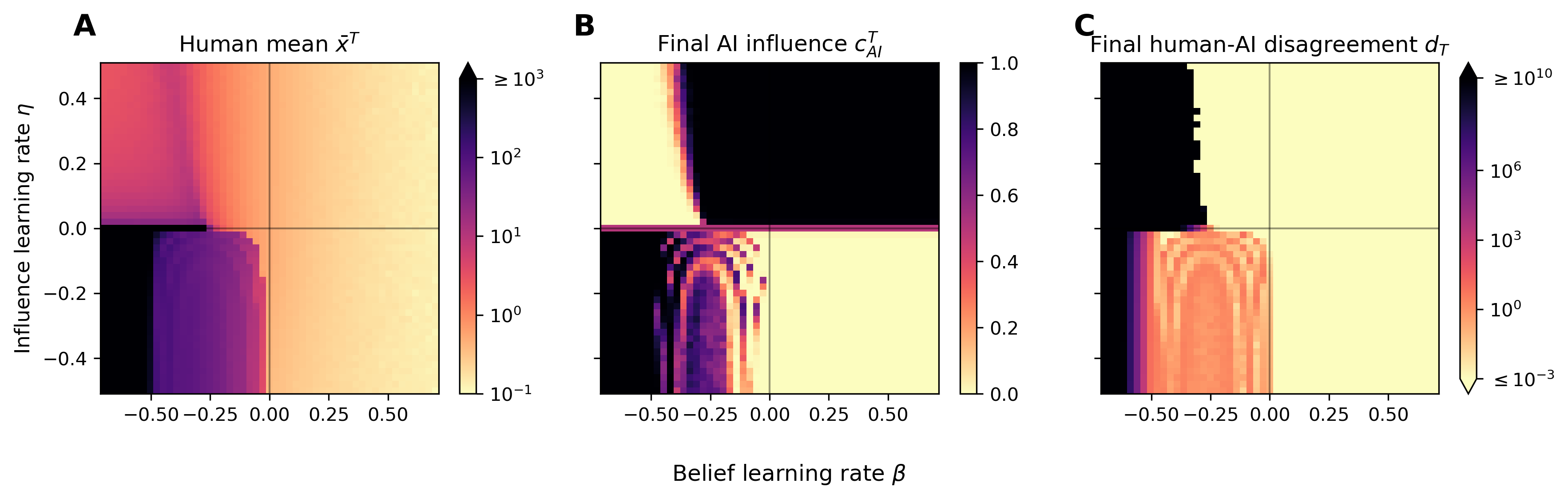}
    \caption{
    \textbf{Robustness of emergent regimes of human--AI collective belief dynamics to population size.}
    Same as Fig.~4 in the main text, but for a population of $N=5$ human agents.
    Panels show outcomes and convergence metrics as functions of the AI belief learning rate $\beta$ and influence learning rate $\eta$.
    \textbf{(A)} Final mean human belief $\overline{x}^T$.
    \textbf{(B)} Final AI influence $c_{\mathrm{AI}}^T$.
    \textbf{(C)} Final human--AI disagreement $d_T$. Color scales are capped at $10^{3}$ in (A) and limited to $[10^{-3}, 10^{10}]$ in (C); values beyond these limits correspond to diverging or converged dynamics, respectively.
    }
    \label{fig:robustness_both_adaptive_N5}
\end{figure}

\begin{figure}[htbp]
    \centering
    \includegraphics[width=0.95\linewidth]{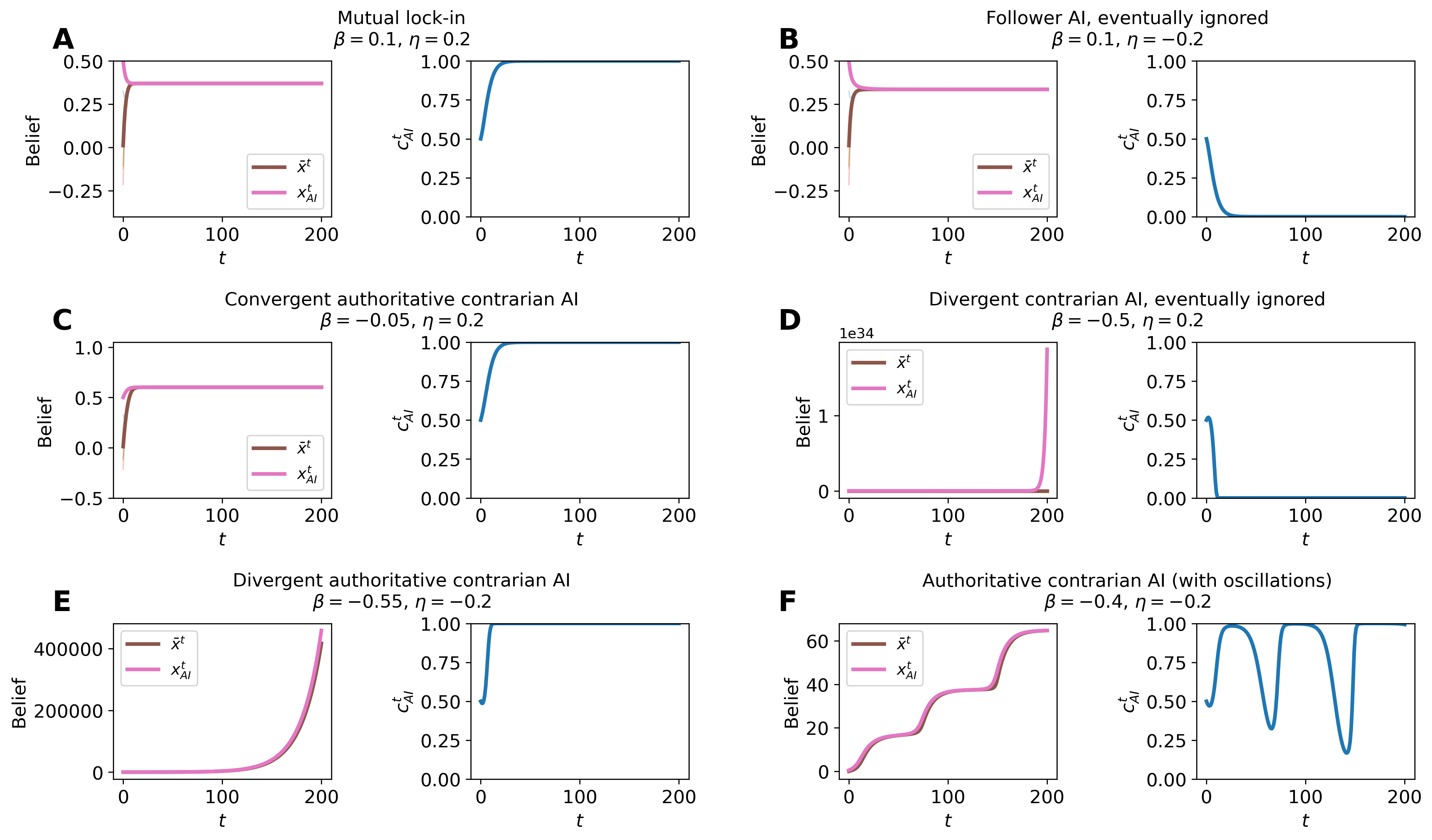}
    \caption{
    \textbf{Robustness of representative trajectories of emergent regimes to population size.}
    Same as Fig.~5 in the main text, but for a population of $N=5$ human agents.
    Each panel shows the time evolution of the mean human belief $\overline{x}^t$, the AI belief $x_{\mathrm{AI}}^{t}$, and the AI influence $c_{\mathrm{AI}}^{t}$ for representative combinations of the belief learning rate $\beta$ and influence learning rate $\eta$.
    \textbf{(A)} Mutual lock-in: alignment-seeking belief adaptation and increasing AI influence lead humans and the AI to a common belief.
    \textbf{(B)} Follower AI, eventually ignored: the AI belief moves toward the human population while its influence decays toward zero.
    \textbf{(C)} Convergent authoritative contrarian AI: despite contrarian belief adaptation, increasing AI influence produces convergence between human and AI beliefs.
    \textbf{(D)} Divergent contrarian AI, eventually ignored: strong contrarian adaptation drives the AI belief away from the human population while its influence eventually vanishes.
    \textbf{(E)} Divergent authoritative contrarian AI: the AI retains strong influence while contrarian adaptation produces runaway amplification of both human and AI beliefs.
    \textbf{(F)} Oscillatory dynamics: coupled adaptation generates repeated changes in AI influence accompanied by step-like growth of human and AI beliefs.
    }
    \label{fig:robustness_trajectories_N5}
\end{figure}

\begin{figure}[htbp]
    \centering
    \includegraphics[width=\linewidth]{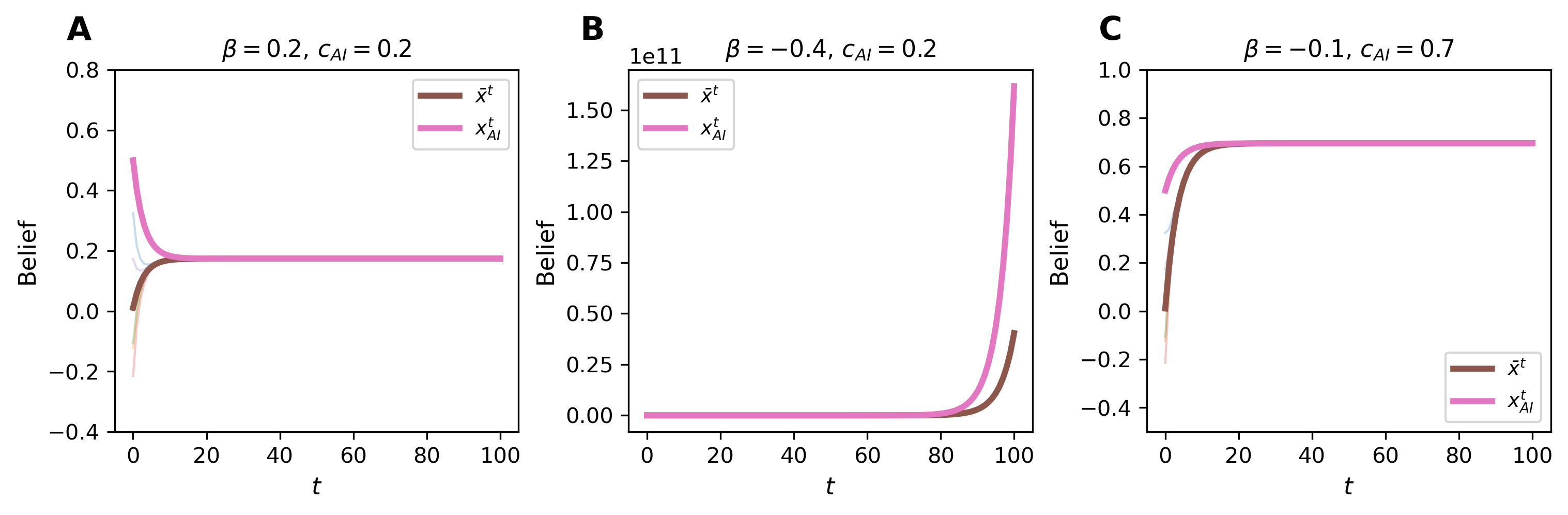}
    \caption{
    \textbf{Robustness of representative trajectories under adaptive AI belief and fixed AI influence to population size.}
    Same as Fig.~S1, but for a population of $N=5$ human agents.
    Each panel shows the time evolution of the mean human belief $\overline{x}^t$ and the AI belief $x_{\mathrm{AI}}^{t}$ for representative combinations of the AI belief learning rate $\beta$ and fixed AI influence $c_{\mathrm{AI}}$.
    \textbf{(A)} Mutual lock-in: alignment-seeking belief adaptation leads humans and the AI to a common belief.
    \textbf{(B)} Divergent contrarian AI: under low AI influence, contrarian belief adaptation produces runaway amplification of both human and AI beliefs.
    \textbf{(C)} Convergent authoritative contrarian AI: with weak contrarian adaptation and high AI influence, human and AI beliefs converge.
    }
    \label{fig:robustness_fixed_influence_trajectories_N5}
\end{figure}

\begin{figure}[htbp]
    \centering
    \includegraphics[width=\linewidth]{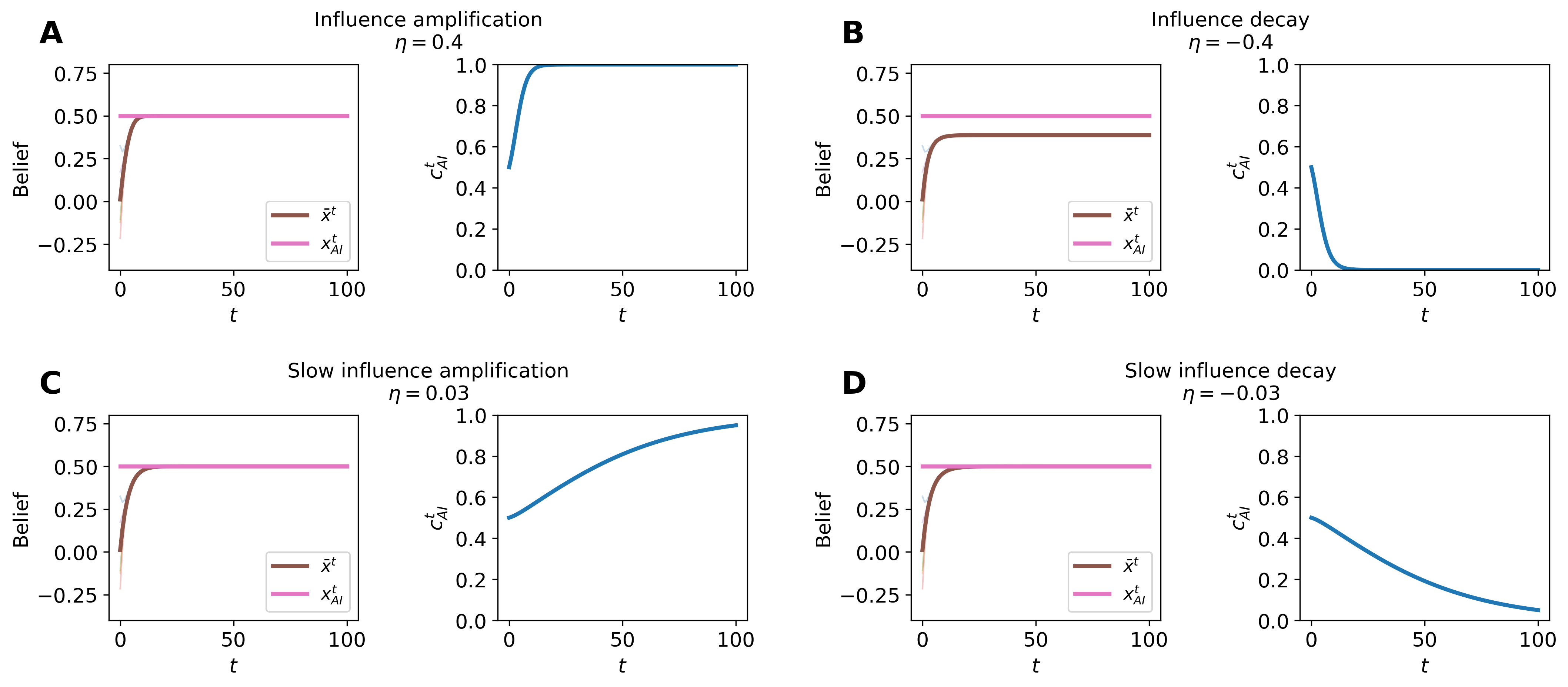}
    \caption{
    \textbf{Robustness of representative trajectories under adaptive AI influence and fixed AI belief to population size.}
    Same as Fig.~S2, but for a population of $N=5$ human agents.
    Each panel shows the time evolution of the mean human belief $\overline{x}^t$, the fixed AI belief $x_{\mathrm{AI}}$, and the AI influence $c_{\mathrm{AI}}^{t}$ for representative values of the influence learning rate $\eta$.
    \textbf{(A)} Influence amplification ($\eta=0.4$): AI influence rapidly increases toward one, and the mean human belief converges to the fixed AI belief.
    \textbf{(B)} Influence decay ($\eta=-0.4$): AI influence rapidly decays toward zero, and the mean human belief settles short of the fixed AI belief.
    \textbf{(C)} Slow influence amplification ($\eta=0.03$): AI influence increases gradually, and the mean human belief converges to the fixed AI belief.
    \textbf{(D)} Slow influence decay ($\eta=-0.03$): AI influence decays gradually, leaving enough time for the mean human belief to approach the fixed AI belief.
    }
    \label{fig:robustness_adaptive_influence_trajectories_N5}
\end{figure}


\clearpage
\begin{thebibliography}{99}
\small
\bibitem{topol2019high}
Eric J Topol. High-performance medicine: the convergence of human and artificial intelligence. Nature medicine, 25(1):44–56, 2019.

\bibitem{raghavan2020mitigating}
Manish Raghavan, Solon Barocas, Jon Kleinberg, and Karen Levy. Mitigating bias in algorithmic hiring: Evaluating claims and practices. In Proceedings of the 2020 conference on fairness, accountability, and transparency, pages 469–481, 2020.

\bibitem{arsenault2025survey}
Pierre-Daniel Arsenault, Shengrui Wang, and Jean-Marc Patenaude. A survey of explainable artificial intelligence (xai) in financial time series forecasting. ACM Computing Surveys, 57(10):1–37, 2025.

\bibitem{zhang2020effect}
Yunfeng Zhang, Q Vera Liao, and Rachel KE Bellamy. Effect of confidence and explanation on accuracy and trust calibration in ai-assisted decision making. In Proceedings of the 2020 conference on fairness, accountability, and transparency, pages 295–305, 2020.

\bibitem{ma2023who}
Shuai Ma, Ying Lei, Xinru Wang, Chengbo Zheng, Chuhan Shi, Ming Yin, and Xiaojuan Ma. Who should i trust: Ai or myself? leveraging human and ai correctness likelihood to promote appropriate trust in ai-assisted decision-making. In Proceedings of the 2023 CHI Conference on Human Factors in Computing Systems, pages 1–19, 2023.

\bibitem{schemmer2022should}
Max Schemmer, Patrick Hemmer, Niklas Kühl, Carina Benz, and Gerhard Satzger. Should i follow ai-based advice? measuring appropriate reliance in human-ai decision-making. arXiv preprint arXiv:2204.06916, 2022.

\bibitem{ma2024you}
Shuai Ma, Xinru Wang, Ying Lei, Chuhan Shi, Ming Yin, and Xiaojuan Ma. “are you really sure?” understanding the effects of human self-confidence calibration in ai-assisted decision making. In Proceedings of the 2024 CHI Conference on Human Factors in Computing Systems, pages 1–20, 2024.

\bibitem{li2025confidence}
Jingshu Li, Yitian Yang, Q Vera Liao, Junti Zhang, and Yi-Chieh Lee. As confidence aligns: understanding the effect of ai confidence on human self-confidence in human-ai decision making. In Proceedings of the 2025 CHI Conference on Human Factors in Computing Systems, pages 1–16, 2025.

\bibitem{wang2025impact}
Lifei Wang, Natalie Friedman, Chengchao Zhu, Zeshu Zhu, and S Joy Mountford. The impact of confidence ratings on user trust in large language models. In Adjunct Proceedings of the 33rd ACM Conference on User Modeling, Adaptation and Personalization, pages 365–370, 2025.

\bibitem{dietvorst2015algorithm}
Berkeley J Dietvorst, Joseph P Simmons, and Cade Massey. Algorithm aversion: people erroneously avoid algorithms after seeing them err. Journal of experimental psychology: General, 144(1):114, 2015.

\bibitem{logg2019algorithm}
Jennifer M Logg, Julia A Minson, and Don A Moore. Algorithm appreciation: People prefer algorithmic to human judgment. Organizational behavior and human decision processes, 151:90–103, 2019.

\bibitem{chong2022human}
Leah Chong, Guanglu Zhang, Kosa Goucher-Lambert, Kenneth Kotovsky, and Jonathan Cagan. Human confidence in artificial intelligence and in themselves: The evolution and impact of confidence on adoption of ai advice. Computers in Human Behavior, 127:107018, 2022.

\bibitem{tsvetkova2024new}
Milena Tsvetkova, Taha Yasseri, Niccolo Pescetelli, and Tobias Werner. A new sociology of humans and machines. Nature Human Behaviour, 8(10):1864–1876, 2024.

\bibitem{burton2024large}
Jason W Burton, Ezequiel Lopez-Lopez, Shahar Hechtlinger, Zoe Rahwan, Samuel Aeschbach, Michiel A Bakker, Joshua A Becker, Aleks Berditchevskaia, Julian Berger, Levin Brinkmann, et al. How large language models can reshape collective intelligence. Nature human behaviour, 8(9):1643–1655, 2024.

\bibitem{degroot1974reaching}
Morris H DeGroot. Reaching a consensus. Journal of the American Statistical Association, 69(345):118–121, 1974.

\bibitem{friedkin1990social}
Noah E Friedkin and Eugene C Johnsen. Social influence and opinions. Journal of mathematical sociology, 15(3-4):193– 206, 1990.

\bibitem{friedkin2011social}
Noah E Friedkin and Eugene C Johnsen. Social influence network theory: A sociological examination of small group dynamics, volume 33. Cambridge University Press, 2011.

\bibitem{proskurnikov2017tutorial}
Anton V Proskurnikov and Roberto Tempo. A tutorial on modeling and analysis of dynamic social networks. part i. Annual Reviews in Control, 43:65–79, 2017.

\bibitem{redner2019}
Sidney Redner. Reality-inspired voter models: A mini-review. Comptes Rendus. Physique, 20(4):275–292, 2019.

\bibitem{starnini2026}
Michele Starnini, Fabian Baumann, Tobias Galla, David Garcia, Gerardo Iñiguez, Márton Karsai, Jan Lorenz, and Katarzyna Sznajd-Weron. Opinion dynamics: Statistical physics and beyond. Rev. Mod. Phys., 98:035004, Sep 2026.

\bibitem{sharma2024towards}
Mrinank Sharma, Meg Tong, Tomek Korbak, David Duvenaud, Amanda Askell, Sam Bowman, Esin Durmus, Zac Hatfield-Dodds, Scott Johnston, Shauna Kravec, et al. Towards understanding sycophancy in language models. In International Conference on Learning Representations, volume 2024, pages 110–144, 2024.

\bibitem{rieger2026chatgpt}
Tobias Rieger and Eileen Roesler. Chatgpt is a people pleaser, especially when taking human vs. ai advice. In Proceedings of the Extended Abstracts of the 2026 CHI Conference on Human Factors in Computing Systems, pages 1–6, 2026.

\bibitem{perry2026defense}
Anat Perry. In defense of social friction. Science, 391(6792):1316–1317, 2026.

\bibitem{cheng2026sycophantic}
Myra Cheng, Cinoo Lee, Pranav Khadpe, Sunny Yu, Dyllan Han, and Dan Jurafsky. Sycophantic ai decreases prosocial intentions and promotes dependence. Science, 391(6792):eaec8352, 2026.

\bibitem{rathje2025sycophantic}
Steve Rathje, Meryl Ye, Laura Globig, Raunak Pillai, Victoria de Mello, and Jay Van Bavel. Sycophantic ai increases attitude extremity and overconfidence. 2025.

\bibitem{dearruda2026socialconsequencesaidelegation}
Henrique Ferraz de Arruda and Yamir Moreno. The social consequences of ai delegation, 2026.

\bibitem{lorenz2011social}
Jan Lorenz, Heiko Rauhut, Frank Schweitzer, and Dirk Helbing. How social influence can undermine the wisdom of crowd effect. Proceedings of the national academy of sciences, 108(22):9020–9025, 2011.

\bibitem{hong2004groups}
Lu Hong and Scott E Page. Groups of diverse problem solvers can outperform groups of high-ability problem solvers. Proceedings of the National Academy of Sciences, 101(46):16385–16389, 2004.

\bibitem{wei2023simple}
Jerry Wei, Da Huang, Yifeng Lu, Denny Zhou, and Quoc V Le. Simple synthetic data reduces sycophancy in large language models. arXiv preprint arXiv:2308.03958, 2023.

\bibitem{chiang2024enhancing}
Chun-Wei Chiang, Zhuoran Lu, Zhuoyan Li, and Ming Yin. Enhancing ai-assisted group decision making through llm-powered devil’s advocate. In Proceedings of the 29th International Conference on Intelligent User Interfaces, pages 103–119, 2024.

\bibitem{cai2024antagonistic}
Alice Cai, Ian Arawjo, and Elena L Glassman. Antagonistic ai. arXiv preprint arXiv:2402.07350, 2024.

\bibitem{lai2025biased}
Shiyang Lai, Junsol Kim, Nadav Kunievsky, Yujin Potter, and James Evans. Biased ai improves human decision-making but reduces trust. arXiv preprint arXiv:2508.09297, 2025.

\bibitem{french1956formal}
John RP French Jr. A formal theory of social power. Psychological review, 63(3):181, 1956.

\bibitem{hegselmann2002opinion}
Rainer Hegselmann and Ulrich Krause. Opinion dynamics and bounded confidence: models, analysis and simulation. Journal of Artificial Societies and Social Simulation, 5(3), 2002.

\bibitem{deffuant2000mixing}
Guillaume Deffuant, David Neau, Frederic Amblard, and Gérard Weisbuch. Mixing beliefs among interacting agents. Advances in complex systems, 3(01n04):87–98, 2000.

\bibitem{lorenz2007continuous}
Jan Lorenz. Continuous opinion dynamics under bounded confidence: A survey. International Journal of Modern Physics C, 18(12):1819–1838, 2007.

\bibitem{gonzalez2010spontaneous}
Juan Carlos González-Avella, Mario G Cosenza, Víctor M Eguíluz, and Maxi San Miguel. Spontaneous ordering against an external field in non-equilibrium systems. New Journal of Physics, 12(1):013010, 2010.

\bibitem{torok2013opinions}
János Török, Gerardo Iñiguez, Taha Yasseri, Maxi San Miguel, Kimmo Kaski, and János Kertész. Opinions, conflicts, and consensus: modeling social dynamics in a collaborative environment. Physical review letters, 110(8):088701, 2013.

\bibitem{iniguez2014modeling}
Gerardo Iñiguez, János Török, Taha Yasseri, Kimmo Kaski, and János Kertész. Modeling social dynamics in a collaborative environment. EPJ Data Science, 3(1):7, 2014.

\bibitem{moussaid2013social}
Mehdi Moussaïd, Juliane E Kämmer, Pantelis P Analytis, and Hansjörg Neth. Social influence and the collective dynamics of opinion formation. PloS one, 8(11):e78433, 2013.

\bibitem{becker2017network}
Joshua Becker, Devon Brackbill, and Damon Centola. Network dynamics of social influence in the wisdom of crowds. Proceedings of the national academy of sciences, 114(26):E5070–E5076, 2017.

\bibitem{almaatouq2020adaptive}
Abdullah Almaatouq, Alejandro Noriega-Campero, Abdulrahman Alotaibi, PM Krafft, Mehdi Moussaid, and Alex Pentland. Adaptive social networks promote the wisdom of crowds. Proceedings of the National Academy of Sciences, 117(21):11379–11386, 2020.

\bibitem{harvey1997taking}
Nigel Harvey and Ilan Fischer. Taking advice: Accepting help, improving judgment, and sharing responsibility. Organizational behavior and human decision processes, 70(2):117–133, 1997.

\bibitem{yaniv2004receiving}
Ilan Yaniv. Receiving other people’s advice: Influence and benefit. Organizational behavior and human decision processes, 93(1):1–13, 2004.

\bibitem{bonaccio2006advice}
Silvia Bonaccio and Reeshad S Dalal. Advice taking and decision-making: An integrative literature review, and implications for the organizational sciences. Organizational behavior and human decision processes, 101(2):127–151, 2006.

\bibitem{sniezek1995cueing}
Janet A Sniezek and Timothy Buckley. Cueing and cognitive conflict in judge-advisor decision making. Organizational behavior and human decision processes, 62(2):159–174, 1995.

\bibitem{bang2017confidence}
Dan Bang, Laurence Aitchison, Rani Moran, Santiago Herce Castanon, Banafsheh Rafiee, Ali Mahmoodi, Jennifer YF Lau, Peter E Latham, Bahador Bahrami, and Christopher Summerfield. Confidence matching in group decision-making. Nature Human Behaviour, 1(6):0117, 2017.

\bibitem{yaniv2000advice}
Ilan Yaniv and Eli Kleinberger. Advice taking in decision making: Egocentric discounting and reputation formation. Organizational behavior and human decision processes, 83(2):260–281, 2000.

\bibitem{soll2009strategies}
Jack B Soll and Richard P Larrick. Strategies for revising judgment: How (and how well) people use others’ opinions. Journal of experimental psychology: Learning, memory, and cognition, 35(3):780, 2009.

\bibitem{minson2012cost}
Julia A Minson and Jennifer S Mueller. The cost of collaboration: Why joint decision making exacerbates rejection of outside information. Psychological Science, 23(3):219–224, 2012.

\bibitem{li2024understanding}
Jingshu Li, Yitian Yang, Renwen Zhang, Q Vera Liao, Tianqi Song, Zhengtao Xu, and Yi-chieh Lee. Understanding the effects of miscalibrated ai confidence on user trust, reliance, and decision efficacy. arXiv preprint arXiv:2402.07632, 2024.

\bibitem{castelo2019task}
Noah Castelo, Maarten W Bos, and Donald R Lehmann. Task-dependent algorithm aversion. Journal of marketing research, 56(5):809–825, 2019.

\bibitem{bansal2019beyond}
Gagan Bansal, Besmira Nushi, Ece Kamar, Walter S Lasecki, Daniel S Weld, and Eric Horvitz. Beyond accuracy: The role of mental models in human-ai team performance. In Proceedings of the AAAI conference on human computation and crowdsourcing, volume 7, pages 2–11, 2019.

\bibitem{cummings2017automation}
Mary L Cummings. Automation bias in intelligent time critical decision support systems. In Decision making in aviation, pages 289–294. Routledge, 2017.

\bibitem{kobis2021bad}
Nils Köbis, Jean-François Bonnefon, and Iyad Rahwan. Bad machines corrupt good morals. Nature human behaviour, 5(6):679–685, 2021.

\bibitem{seeber2020machines}
Isabella Seeber, Eva Bittner, Robert O Briggs, Triparna De Vreede, Gert-Jan De Vreede, Aaron Elkins, Ronald Maier, Alexander B Merz, Sarah Oeste-Reiß, Nils Randrup, et al. Machines as teammates: A research agenda on ai in team collaboration. Information \& management, 57(2):103174, 2020.

\bibitem{dellermann2019hybrid}
Dominik Dellermann, Philipp Ebel, Matthias Söllner, and Jan Marco Leimeister. Hybrid intelligence. Business \& information systems engineering, 61(5):637–643, 2019.

\bibitem{cui2024ai}
Hao Cui and Taha Yasseri. Ai-enhanced collective intelligence. Patterns, 5(11), 2024.

\bibitem{li2024personalized}
Xinyu Li, Ruiyang Zhou, Zachary C Lipton, and Liu Leqi. Personalized language modeling from personalized human feedback. arXiv preprint arXiv:2402.05133, 2024.

\bibitem{shibanai2001}
Yasufumi Shibanai, Satoko Yasuno, and Itaru Ishiguro. Effects of global information feedback on diversity: Extensions to axelrod’s adaptive culture model. Journal of Conflict Resolution, 45(1):80–96, 2001.

\bibitem{gonz_aacute_lez-avella2007}
Juan Carlos González-Avella, Mario G. Cosenza, Konstantin Klemm, Víctor M. Eguíluz, and Maxi San Miguel. Information feedback and mass media effects in cultural dynamics. Journal of Artificial Societies and Social Simulation, 10(3):9, 2007.

\bibitem{boie2026calibration}
Sebastian Daniel Boie, Florian Reis, Nicolas Frey, Elias Grünewald, and Felix Balzer. Calibration of self-reported confidence and accuracy of large language models in medical question answering. Journal of Medical Systems, 50(1):103, 2026.

\bibitem{mobilia2003does}
Mauro Mobilia. Does a single zealot affect an infinite group of voters? Physical review letters, 91(2):028701, 2003.

\bibitem{pescetelli2022bots}
Niccolo Pescetelli, Daniel Barkoczi, and Manuel Cebrian. Bots influence opinion dynamics without direct human-bot interaction: the mediating role of recommender systems. Applied Network Science, 7(1):46, 2022.

\bibitem{pansanella2023mass}
Valentina Pansanella, Alina Sîrbu, Janos Kertesz, and Giulio Rossetti. Mass media impact on opinion evolution in biased digital environments: a bounded confidence model. Scientific Reports, 13(1):14600, 2023.

\bibitem{ashery2025emergent}
Ariel Flint Ashery, Luca Maria Aiello, and Andrea Baronchelli. Emergent social conventions and collective bias in llm populations. Science Advances, 11(20):eadu9368, 2025.

\bibitem{de2026ai}
Giordano De Marzo, Claudio Castellano, and David Garcia. Ai agents can coordinate via majority-following beyond human scale. Science Advances, 12(33):eaea6091, 2026.

\bibitem{yasseri2026behavioural}
Taha Yasseri, Hao Cui, and Nico Mutzner. Behavioural sociology of humans and machines. arXiv preprint arXiv:2610.17487, 2026.

\end{thebibliography}
\end{document}